\documentclass[11pt,a4paper]{article}

\usepackage[utf8]{inputenc}  
\usepackage[T1]{fontenc}
\usepackage[english]{babel}
\usepackage[left=22mm, right=22mm, top=22mm, bottom=22mm]{geometry}
\usepackage{amsmath, amssymb, amsfonts}
\usepackage{graphicx}
\usepackage{booktabs}
\usepackage{tabularx}
\usepackage{float}
\usepackage{cite}
\usepackage[colorlinks=true, linkcolor=blue, citecolor=blue, urlcolor=blue]{hyperref}

\newenvironment{adjustwidth}[2]{}{}
\newlength{\extralength}
\newlength{\fulllength}
\begin{document}

\begin{center}
  {\Large\bfseries Two-Photon $W^+W^-$ Production from the LHC to CEPC}\\[10pt]
  {\large Yuri A. Kulchitsky$^{1,2,*}$ and Andrey Yu. Manko$^{2}$}\\[6pt]
  {\small\itshape
  $^{1}$ Joint Institute for Nuclear Research, 141980 Dubna, Russia\\
  $^{2}$ B. I. Stepanov Institute of Physics, National Academy of Sciences of Belarus, 220072 Minsk, Belarus\\
  $^{*}$ Corresponding author: \texttt{Yuri.Koultchitski@cern.ch}, \texttt{kulchitsky@jinr.ru}
  }\\[8pt]
  {\small December 29, 2026}
\end{center}

\vspace{6pt}
\begin{abstract}
\noindent A comprehensive assessment of $W$-boson pair production via photon-photon fusion ($\gamma\gamma \rightarrow W^+W^-$) from the Large Hadron Collider (LHC) to future circular electron-positron colliders is presented. Starting from the Equivalent Photon Approximation, the theoretical progression from elastic dipole form factors to data-driven \textit{LUXqed} photon parton distribution functions (PDFs) constrained by deep inelastic scattering structure functions ($F_2$ and $F_L$) is traced. Both purely elastic ($pp \rightarrow p W^+W^- p$) and proton-dissociative ($pp \rightarrow p^{(*)} W^+W^- X$) modes are examined, highlighting impact-parameter-dependent eikonal soft survival probabilities ($S^2_{\text{eik}}$) and next-to-leading-order (NLO) electroweak Sudakov corrections regulating high-mass tails ($M_{WW} \gg M_W$). Experimentally, Run~2 measurements at $\sqrt{s} = 13\text{ TeV}$ in the $W^+W^- \rightarrow e^\pm\mu^\mp\nu\bar{\nu}$ channel are reviewed, focusing on the ATLAS observation ($8.4\sigma$, $\sigma_{\text{fid}} = 3.13 \pm 0.31\,\text{(stat.)} \pm 0.28\,\text{(syst.)}\text{ fb}$) and CMS analyses. Background-suppression strategies, including central track vetoes ($n_{\text{tracks}} = 0$) and forward proton tagging with the AFP and CMS-TOTEM PPS Roman Pot spectrometers ($M_{\gamma\gamma} = \sqrt{s\xi_1\xi_2}$), are detailed. Finally, 95\% C.L. constraints on dimension-8 SMEFT operators ($f_{M,i}/\Lambda^4 \sim 10^{-1}\text{ TeV}^{-4}$, $f_{T,i}/\Lambda^4 \sim 10^{-2}\text{ TeV}^{-4}$), unitarity bounds, and precision projections for LHC Run~3, HL-LHC, CEPC, FCC-ee, and multi-TeV colliders are outlined.
\end{abstract}

\noindent\textbf{Keywords:} two-photon physics; photon-photon fusion; $W$-boson pair production; LHC; ATLAS Collaboration; CMS Collaboration; Beyond the Standard Model; CEPC.

\vspace{10pt}

\section{Introduction}
\label{sec:intro}

The exclusive and semi-exclusive pair production of $W$ bosons via photon-photon fusion,
\begin{equation}
\label{eq:ggww}
    \gamma\gamma \rightarrow W^+W^-,
\end{equation}
at the Large Hadron Collider (LHC) constitutes a cornerstone of the precision electroweak (EW) physics program and a premier probe for physics Beyond the Standard Model (BSM). Within the non-Abelian $SU(2)_L \times U(1)_Y$ gauge architecture of the Standard Model (SM), the triple ($\gamma WW$) and quartic ($\gamma\gamma WW$) gauge-boson self-interactions are uniquely fixed by local gauge invariance and unitarity cancellations between $t$-channel, $u$-channel, and contact quartic amplitudes. Any subtle deviation from the predicted SM production rate---most notably a kinematic enhancement in the high-invariant-mass tail ($M_{WW} \gg M_W$)---provides a direct, model-independent signature of heavy new physics parameterized via higher-dimensional operators in the SM Effective Field Theory (SMEFT).

\begin{figure}[H]
\centering
\includegraphics[width=0.42\textwidth]{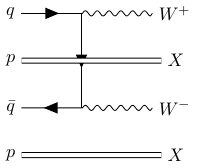}
\caption{Feynman diagram for the inclusive QCD-dominated background process $pp \rightarrow W^+W^- + X$.}
\label{fig:qcd_background}
\end{figure}

In contrast to conventional proton-proton ($pp$) scattering governed by strong-interaction color dynamics, photon-induced $W^+W^-$ production is predominantly driven by electroweak Ultra-Peripheral Collisions (UPCs)~\cite{Baltz:2007kq}. These interactions occur when the transverse impact parameter $b$ between the colliding hadrons exceeds the sum of their nuclear radii ($b > 2R_p$), a geometric regime that strongly suppresses short-range hadronic overlap and isolates pure electromagnetic quantum field interactions~\cite{Bertulani:2005ru}.  The leading SM topologies governing this final state are contrasted in Fig.~\ref{fig:qcd_background} and Fig.~\ref{fig:production_topologies_all}a: the dominant QCD-induced inclusive background ($pp \rightarrow W^+W^- + X$) proceeds via color-charged quark-antiquark annihilation or gluon fusion, whereas the targeted purely elastic photon-fusion signal ($pp \rightarrow pW^+W^-p$) proceeds purely through colorless gauge-boson exchange.

While quartic gauge couplings in two-photon interactions were initially explored at the Large Electron-Positron (LEP) collider~\cite{LEP-Electroweak:2013fbe} and exclusive two-photon production benchmarks were validated at the Fermilab Tevatron by the CDF
 Collaboration~\cite{CDF:2009_exclusive}, 
the transition to the multi-TeV center-of-mass energies of the LHC ($\sqrt{s} = 13$ and $14\text{ TeV}$) opens an unprecedented kinematic phase space.
Ultra-relativistic proton bunches generate intense Lorentz-contracted electromagnetic fields whose spectral density is formalized as a flux of quasi-real, collinear photons within the Equivalent Photon Approximation (EPA)~\cite{Budnev:1975po,Fermi:1924tc}. Although the coherent photon flux scales as $Z^2 = 1$ for protons, the large beam Lorentz factor ($\gamma_L = E_{\text{beam}}/m_p \sim 7000$) extends the accessible two-photon invariant mass spectrum well into the TeV regime, effectively transforming the LHC into a high-energy photon-photon collider capable of probing energy scales far beyond direct resonance thresholds.

\begin{figure}[htb!]
\centering
\includegraphics[width=0.68\textwidth]{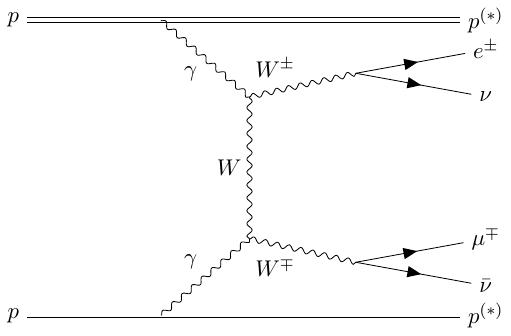}
\caption{Complete Feynman diagram mapping out $pp \rightarrow p^{(*)}W^+W^-p^{(*)}$ production via photon fusion, followed by leptonic decays into different-flavor dileptons and missing neutrinos.}
\label{fig:full_cascade}
\end{figure}

At the same time, translating this conceptual picture into a precision collider observable requires overcoming major theoretical and experimental challenges. On the theoretical side, accurate predictions must account for the composite structure of the proton: alongside purely elastic photon emission, single- and double-proton dissociative pathways contribute substantially to the observed yield, while secondary soft hadronic rescattering between spectator partons necessitates impact-parameter-dependent soft survival probabilities ($S^2_{\text{eik}}$) and higher-order electroweak radiative  corrections~\cite{Manko:2020ww}.  Experimentally, both the ATLAS and CMS collaborations isolate this rare electroweak signature in the clean, opposite-sign, different-flavor dilepton decay mode ($W^+W^- \to e^\pm\mu^\mp\nu\bar{\nu}$), which naturally suppresses resonant Drell--Yan backgrounds ($\gamma^*/Z \to e^+e^-/\mu^+\mu^-$). The complete event cascade is illustrated in Fig.~\ref{fig:full_cascade} and follows the topology:
\begin{equation}
\label{eq:signal_topology}
    pp \xrightarrow{\gamma\gamma} p^{(*)} W^+W^- p^{(*)} \longrightarrow p^{(*)} e^\pm\mu^\mp \nu\bar{\nu} p^{(*)},
\end{equation}
where $p^{(*)}$ denotes either an intact forward-scattered proton or a low-mass diffractively dissociated hadronic remnant ($X$).

Extracting this sub-femtobarn signal amidst overwhelming SM backgrounds represents a formidable experimental task. As summarized in Table~\ref{tab:cross_sections}, inclusive strong-interaction processes---dominated by quark-antiquark annihilation ($q\bar{q} \to W^+W^-$), gluon-gluon fusion ($gg \to W^+W^-$)~\cite{Ohnemus:1991kk}, and top-quark pair production ($t\bar{t} \to b\bar{b}W^+W^-$)---exceed the photon-induced signal cross-section by several orders of magnitude.

\begin{table}[htb!]
\caption{Production cross-sections for the $\gamma\gamma \to W^+W^-$ signal components and dominant Standard Model background channels at the LHC ($\sqrt{s} = 13$~TeV) within typical fiducial or inclusive bounds.}
\label{tab:cross_sections}
\begin{adjustwidth}{-\extralength}{0cm}
\footnotesize
\newcolumntype{L}{>{\raggedright\arraybackslash}X}
\begin{tabularx}{\fulllength}{@{}l L L c@{}}
\toprule
\textit{Process Category} & \textit{Specific Channel} & \textit{Topology / Component} & \textit{Cross-section [fb]} \\ 
\midrule
\textit{Signal} & $\gamma\gamma \to W^+W^-$ & Pure Elastic ($pp \to pWWp$) & $\sim 1.0\text{--}1.5$ \\
 & & Single Dissociation ($pp \to p^{(*)}WWX$) & $\sim 2.0\text{--}2.5$ \\
 & & Double Dissociation ($pp \to XWWX$) & $\sim 0.5\text{--}1.0$ \\ 
\midrule
\textit{Backgrounds} & Inclusive $W^+W^-$ & $q\bar{q} \to W^+W^-$ \& $gg \to W^+W^-$ & $\sim 1.15 \times 10^5$ \\
 & Top Quark Pairs & $t\bar{t} \to b\bar{b}W^+W^-$ & $\sim 8.3 \times 10^5$ \\
 & Drell--Yan & $\gamma^*/Z \to \tau^+\tau^- \to e^\pm\mu^\mp + 4\nu$ & $\sim 2.5 \times 10^4$ \\
 & Non-resonant Lepton Pairs & $\gamma\gamma \to e^+e^- / \mu^+\mu^-$ (Fake $E_{\text{T}}^{\text{miss}}$) & $\sim 5.0 \times 10^4$ \\ 
\bottomrule
\end{tabularx}
\end{adjustwidth}
\end{table}

Even when comparing against inclusive $W^+W^-$ production alone ($\sigma_{\text{inclusive}} \sim 115\text{ pb}$), the inclusive photon-fusion rate is suppressed by roughly two orders of magnitude:
\begin{equation}
\label{eq:cross_section_ratio}
    \frac{\sigma(\gamma\gamma \to W^+W^-)}{\sigma_{\text{inclusive}}(pp \to W^+W^- + X)} \sim \mathcal{O}(10^{-2}).
\end{equation}
To overcome this unfavorable signal-to-background ratio, LHC analyses rely on two complementary experimental strategies that exploit the color-singlet nature of two-photon exchange~\cite{Khoze:2000wk,Bjorken:1992er}. First, central detector analyses enforce a strict charged-particle track veto ($n_{\text{tracks}} = 0$) around the dilepton primary vertex, isolating the characteristic central ``rapidity gap'' devoid of hadronic fragmentation. Second, dedicated forward proton spectrometers---the ATLAS Forward Proton (AFP) detector and the CMS-TOTEM Precision Proton Spectrometer (PPS)---directly tag intact scattered protons hundreds of meters downstream from the interaction point, providing full kinematic reconstruction of the $\gamma\gamma$ system despite undetected final-state neutrinos.

As the LHC program progresses through Run~3 toward the High-Luminosity LHC (HL-LHC) era and lays the groundwork for next-generation circular lepton and hadron colliders, the $\gamma\gamma \rightarrow W^+W^-$ channel offers a uniquely clean window into electroweak symmetry breaking and anomalous quartic gauge couplings (aQGCs)~\cite{Pieri:2006re}, largely free from the non-perturbative QCD color-reconnection and hadronization uncertainties that limit conventional hadronic measurements.

The remainder of this review is organized as follows. Section~\ref{sec:theory} outlines the modern theoretical state of the art, detailing the data-driven LUXqed photon parton distribution formalism, impact-parameter-dependent soft survival probabilities, and higher-order electroweak Sudakov corrections. Section~\ref{sec:experimental} summarizes the experimental status at the LHC, focusing on the milestone Run~2 observations by the ATLAS and CMS collaborations and the central track-veto techniques used for signal extraction. Section~\ref{subsec:modeling} provides a detailed breakdown of theoretical modeling frameworks for both proton-dissociative and purely elastic production channels, alongside cross-section predictions from \textsc{SuperChic~4} and \textsc{MadGraph5\_aMC@NLO}. Section~\ref{sec:mechanism} reviews the underlying photon-fusion kinematics, fiducial selection criteria, Monte Carlo simulation architectures, and dominant SM backgrounds. Section~\ref{sec:bsm} examines the sensitivity of the $\gamma\gamma \rightarrow W^+W^-$ process to physics beyond the SM through dimension-8 SMEFT operators and anomalous quartic gauge couplings. Section~\ref{sec:proton_tagging} discusses forward proton tagging instrumentation using the AFP and CMS-TOTEM PPS Roman Pot spectrometers to achieve full kinematic closure. Section~\ref{sec:discussion} addresses the key theoretical and instrumental challenges, including proton dissociation uncertainties, dynamical survival factor variations, EFT unitarity bounds, and spectrometer acceptance limits. Finally, Section~\ref{sec:outlook} presents the future experimental outlook across LHC Run~3, the High-Luminosity LHC, and next-generation circular lepton and energy-frontier colliders, while Section~\ref{sec:conclusion} summarizes the main conclusions of this review.

\section{Theoretical State of the Art} \label{sec:theory}

Modern collider calculations go beyond simplified static approximations to meet the precision requirements of high-energy electroweak measurements. Accurately describing the multi-TeV tails of photon-induced processes at the LHC requires combining data-driven parameterizations of nucleon structure with kinematics-dependent inelastic screening corrections.

\subsection{LUXqed Photon PDF Formalism} \label{subsec:luxqed}

Advanced phenomenological studies replace historical, model-dependent photon flux approximations with the model-independent \textit{LUXqed framework}~\cite{Manohar:2016njn,Manohar:2017eqh}. This approach computes the collinear photon parton density, $x\gamma(x, \mu^2)$, via a direct integration over the inelastic proton structure functions $F_2(x, Q^2)$ and $F_L(x, Q^2)$, which are constrained by lepton-hadron deep inelastic scattering data~\cite{Gribov:1972ri,Chekanov:2002pv,Aaron:2009aa}:
\begin{equation}
\label{eq:luxqed_pdf}
x\gamma(x, \mu^2) = \frac{1}{2\pi\alpha_{\text{em}}} \int_x^1 \frac{dz}{z} \left[ z P_{\gamma q}(z) \int_{\frac{x^2 m_p^2}{1-z}}^{\frac{\mu^2}{1-z}} \frac{dQ^2}{Q^2} F_2\left(\frac{x}{z}, Q^2\right) - z^2 F_L\left(\frac{x}{z}, \mu^2\right) \right] + \Delta\gamma_{\text{elastic}}
\end{equation}
where $P_{\gamma q}(z) = \frac{1 + (1-z)^2}{z}$ represents the unregulated quark-to-photon splitting kernel, $m_p$ is the physical rest mass of the proton, and $\Delta\gamma_{\text{elastic}}$ isolates the low-$Q^2$ elastic form factor components without background contamination~\cite{Borkowski:1974zm}.

\subsection{Dynamical Soft Survival Probabilities} \label{subsec:survival}

Since protons are color-charged composite hadrons, secondary soft QCD interactions frequently occur alongside the primary electroweak field exchange~\cite{Frankfurt:2006jp}. These multi-parton interactions generate secondary particles that populate the central detector volume and dissociate the spectator protons, thereby destroying the trackless rapidity-gap signature~\cite{Bjorken:1992er,Khoze:2000wk}. Modern event generators evaluate this spatial dependency via a kinematics-driven \textit{Soft Survival Probability factor}, $S^2_{\text{eik}}$, calculated on an event-by-event basis using multi-channel eikonal scattering models~\cite{Khoze:2013uia,Khoze:2021gsc}:
\begin{equation}
\label{eq:survival_prob}
S^2_{\text{eik}} = \frac{\int d^2\mathbf{b}_1 d^2\mathbf{b}_2 \, |\mathcal{M}(\hat{s}, \mathbf{b}_1, \mathbf{b}_2)|^2 \, \Omega(\mathbf{b}_1 + \mathbf{b}_2)}{\int d^2\mathbf{b}_1 d^2\mathbf{b}_2 \, |\mathcal{M}(\hat{s}, \mathbf{b}_1, \mathbf{b}_2)|^2}
\end{equation}
where the vectors $\mathbf{b}_1, \mathbf{b}_2$ define the transverse impact parameters of the interacting partons, $\mathcal{M}$ represents the hard matrix element of the fundamental photon-fusion interaction, and $\Omega$ acts as the eikonal screening opacity matrix quantifying secondary inelastic collision probability~\cite{Block:2014pva}.

\subsection{Electroweak Higher-Order Corrections} \label{subsec:ew_corrections}

In high-invariant-mass regimes ($M_{WW} \gg M_W$), virtual next-to-leading-order (NLO) electroweak loop corrections induce large, negative, logarithmically enhanced contributions known as \textit{electroweak Sudakov logarithms}~\cite{Denner:2000jv,Chiesa:2019nqb}:
\begin{equation}
\label{eq:sudakov}
\delta_{\text{Sudakov}} \propto -\frac{\alpha_{\text{em}}}{\pi \sin^2\theta_W} \ln^2\left(\frac{\hat{s}}{M_W^2}\right)
\end{equation}
These radiative corrections grow rapidly with the partonic center-of-mass energy $\sqrt{\hat{s}}$, suppressing the multi-TeV differential cross-section tails ($d\sigma/dM_{WW}$ and $d\sigma/dp_{\text{T}}$) by approximately 20\%~\cite{Beenakker:1993tt}, as demonstrated in dedicated leading- and next-to-leading-order differential cross-section calculations for two-photon $W^+W^-$ production at hadron and lepton colliders~\cite{Manko:2020ww,Manko:2018ww_nlo}. High-precision frameworks incorporate automated resummation schemes for these logarithmic terms to prevent unphysical cross-section inflation, which is essential for establishing reliable bounds on anomalous quartic gauge couplings~\cite{Manko:2020ww,Bierweiler:2012kw,Manko:2018ww_nlo}.

In analytical and automated loop calculations, one-loop self-energy, vertex, and box amplitudes are routinely generated and reduced using symbolic packages such as \textsc{FeynArts}/\textsc{FormCalc}~\cite{Hahn:2000kx}, \textsc{FeynCalc}~\cite{Shtabovenko:2020gxv}, and \textsc{CalcHEP}~\cite{Belyaev:2012qa}, ensuring exact cancellation of ultraviolet and infrared divergences when combined with soft-photon bremsstrahlung.

\subsection{Comparison of Theoretical Predictions} \label{subsec:theory_table}

Cross-section modeling for $\gamma\gamma \rightarrow W^+W^-$ has evolved significantly past semi-classical frameworks. Integrating realistic photon densities, handling structural features of single and double proton-dissociative states, and calculating virtual high-energy loops substantially alters expected event rates in sensitive kinematic regimes.

Table~\ref{tab:theoretical_predictions} contrasts the fiducial cross-section predictions across alternative theoretical schemes at $\sqrt{s}=13\text{ TeV}$ with the benchmark ATLAS experimental observation.

\begin{table}[htb!]
\caption{Fiducial cross-section predictions ($\sigma_{\text{fid}}$) for the separate channels of the $\gamma\gamma \rightarrow W^+W^-$ interaction across primary theoretical frameworks at $\sqrt{s}=13\text{ TeV}$.}
\label{tab:theoretical_predictions}
\begin{adjustwidth}{-\extralength}{0cm}
\footnotesize
\newcolumntype{L}{>{\raggedright\arraybackslash}X}
\begin{tabularx}{\fulllength}{@{}l L L >{\raggedright\arraybackslash}p{2.7cm}@{}}
\toprule
\textit{Framework / Model} 
& \textit{Elastic Component ($\sigma_{\text{el}}$)} 
& \textit{Dissociative Component ($\sigma_{\text{diss}}$)} 
& \textit{Total Predicted $\sigma_{\text{fid}}$} \\
\midrule
\textit{\textsc{SuperChic} 4 Baseline}~\cite{Harland-Lang:2020veo,Khoze:2021gsc} & $0.71 \pm 0.02\text{ fb}$ & $1.63 \pm 0.25\text{ fb}$ & $2.34 \pm 0.27\text{ fb}$ \\
(LUXqed Flux + Dynamic $S^2_{\text{eik}}$ Weights) & (Suppressed by $\sim 15\%$) & (Includes resonant states~\cite{Christy:2007cb,DaSilveira:2014mda}) & \\
\midrule
\textit{NLO EW + Resummed}~\cite{Denner:2000jv,Chiesa:2019nqb,Bierweiler:2012kw,Manko:2020ww} & --- & --- & $2.10 \pm 0.24\text{ fb}$ \\
(High-$M_{WW}$ Sudakov Damping) & & & (TeV tail suppressed) \\
\midrule
\midrule
\textit{ATLAS Run 2 Data}~\cite{Aad:2020iws} & 
$0.89 \pm 0.15\,\text{(stat.)} \pm 0.10\,\text{(syst.) fb}$  & 
$2.24 \pm 0.28\,\text{(stat.)} \pm 0.22\,\text{(syst.) fb}$ & 
$\mathbf{3.13 \pm 0.42\text{ fb}}$ \\
(Observed Experimental Results) & 
& & (Significance: $8.4\sigma$) \\
\bottomrule
\end{tabularx}
\end{adjustwidth}
\end{table}

The analytical trajectory summarized in Table~\ref{tab:theoretical_predictions} exposes several specific quantum-mechanical effects:
\begin{itemize}
    \item \textit{Hadronic Screening Suppression:} Transitioning from collinear LUXqed parameterizations to multi-differential \textsc{SuperChic~4} configurations triggers spatial soft survival constraints ($S^2_{\text{eik}}$). This simulates secondary strong interactions, lowering the exclusive elastic rate to match experimental tracking environments.
    \item \textit{Loop-Induced High-Mass Damping:} Expanding calculations to Next-to-Leading Order (NLO) electroweak precision incorporates negative virtual loop terms. These Electroweak Sudakov logarithms curb un-unitarized cross-section growth at high energies.
    \item \textit{Continuum Transition Divergence:}     Residual discrepancies between eikonal model predictions and LHC measurements indicate the need for improved modeling of low-mass baryon resonance regions ($M_X < 3.5\text{ GeV}$) near the proton-dissociation threshold.
\end{itemize}

\begin{figure}[htb!]
\centering
\includegraphics[width=0.92\textwidth]{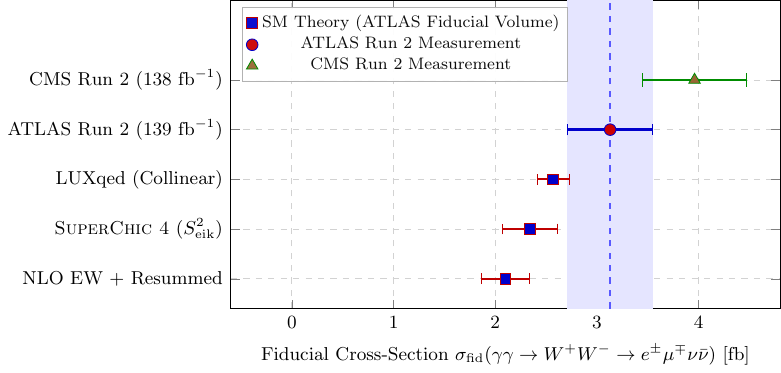}
\caption{Comparison of the measured ATLAS ($\sigma_{\text{fid}} = 3.13 \pm 0.31\,\text{(stat.)} \pm 0.28\,\text{(syst.)}\text{ fb}$)~\cite{Aad:2020iws} and CMS ($\sigma_{\text{fid}} = 3.96^{+0.53}_{-0.51}\text{ fb}$, evaluated in its dedicated fiducial phase space)~\cite{CMS-SMP-24-019} cross-sections at $\sqrt{s} = 13\text{ TeV}$ with theoretical predictions 
\textsc{SuperChic~4} incorporating eikonal soft survival factors~\cite{Harland-Lang:2020veo,Khoze:2013uia,Khoze:2021gsc}, and NLO electroweak resummed calculations~\cite{Denner:2000jv,Chiesa:2019nqb,Bierweiler:2012kw,Manko:2020ww}. The shaded vertical band denotes the total ATLAS experimental uncertainty.}
\label{fig:xsec_comparison_plot}
\end{figure}

A visual summary of the progressive theoretical refinements relative to the Run~2 measurements from ATLAS~\cite{Aad:2020iws} and CMS~\cite{CMS-SMP-24-019} is presented in Fig.~\ref{fig:xsec_comparison_plot}. 
Within the ATLAS fiducial phase space, the baseline \textsc{SuperChic~4} prediction incorporating impact-parameter-dependent soft survival probabilities ($S^2_{\text{eik}}$) yields $\sigma_{\text{fid}} = 2.34 \pm 0.27\text{ fb}$, while including high-$M_{WW}$ electroweak Sudakov resummation lowers the baseline to $2.10 \pm 0.24\text{ fb}$.
These predictions remain compatible with the ATLAS measurement ($\sigma_{\text{fid}} = 3.13 \pm 0.42\text{ fb}$)~\cite{Aad:2020iws} within approximately $1.5\text{--}2.0\sigma$. In a complementary central track-veto analysis using $138\text{ fb}^{-1}$ of Run~2 data within its dedicated fiducial selection, the CMS Collaboration measured $\sigma_{\text{fid}} = 3.96^{+0.53}_{-0.51}\text{ fb}$ (corresponding to a total photon-fusion cross-section of $643^{+82}_{-78}\text{ fb}$), in good agreement with its corresponding SM expectation of $3.87 \pm 0.77\text{ fb}$~\cite{CMS-SMP-24-019}.

\section{Experimental Status and Signal Extraction} 
\label{sec:experimental}

The observation of $W$-boson pair production via photon-photon fusion at the LHC was established by the ATLAS Collaboration using the full Run~2 dataset, corresponding to an integrated luminosity of $139\text{ fb}^{-1}$ at $\sqrt{s} = 13\text{ TeV}$~\cite{Aad:2020iws}.  This measurement was complemented by parallel analyses performed by the CMS Collaboration utilizing both dedicated central tracker configurations~\cite{CMS:2022gkf,CMS-SMP-24-019} and forward proton spectrometers~\cite{CMS:2020pni,CMS:2016vbe}, which built upon foundational constraints established during the 8~TeV Run 1 operational phase~\cite{CMS:2016the,ATLAS:2016dfp}. Both collaborations targeted the different-flavor leptonic decay channel ($W^+W^- \to e^\pm\mu^\mp\nu\bar{\nu}$), which provides a significantly cleaner experimental signature than same-flavor modes by eliminating large resonant Drell--Yan backgrounds ($\gamma^*/Z \to e^+e^- / \mu^+\mu^-$) and suppressing non-resonant lepton pair fakes.

To isolate this sub-femtobarn electroweak signal from dominant SM backgrounds---primarily inclusive $q\bar{q}/gg \to W^+W^-$ and $t\bar{t}$ production---ATLAS applies a strict charged-particle track veto designed to exploit the absence of color flow between the colliding photons. To suppress background contributions from pile-up interactions, this exclusivity requirement is restricted to reconstructed tracks originating from the primary interaction vertex within a narrow longitudinal impact-parameter window, establishing an effective rapidity-gap selection that reduces QCD backgrounds by several orders of magnitude. While traditional hadronic processes stretch color strings across the central detector volume and produce dense particle sprays~\cite{Ohnemus:1991kk}, the primary vertex in a pure photon-fusion interaction remains isolated~\cite{Khoze:2000wk,Bjorken:1992er}.

The experimental event selection required exactly two opposite-charge, different-flavor leptons ($e$ and $\mu$) with transverse momentum $p_{\text{T}}^{\ell} > 20\text{ GeV}$ and pseudorapidity $|\eta^{\ell}| < 2.47$. To suppress the enormous background from pile-up interactions (simultaneous soft proton-proton collisions), a specialized track-veto criterion was enforced:
\begin{equation}
    n_{\text{tracks}} = 0 \quad \text{within} \quad |z - z_{\text{vtx}}| < 1\text{ mm} \quad \text{for} \quad p_{\text{T}}^{\text{track}} > 500\text{ MeV},
\end{equation}
where $z_{\text{vtx}}$ is the longitudinal coordinate of the dilepton primary vertex. This condition demands that no additional charged particle tracks with $p_{\text{T}} > 500\text{ MeV}$ originate within $1\text{ mm}$ of the lepton production point, establishing a highly efficient ``rapidity gap'' filter that strips away QCD background entries by several orders of magnitude. Residual top-quark backgrounds were further suppressed by a hard $b$-jet veto, while tracking efficiency systematic uncertainties were tightly controlled via data-driven $Z$-boson calibration samples~\cite{ATLAS:2016gji,CMS:2014mxa}.

The measurement achieved an observed statistical significance of $8.4\sigma$ ($6.7\sigma$ expected), constituting the first observation of this process at the LHC. After subtracting remaining backgrounds via a data-driven profile likelihood fit, the ATLAS fiducial cross-section was measured to be:
\begin{equation}
    \sigma_{\text{fid}} = 3.13 \pm 0.31\,\text{(stat.)} \pm 0.28\,\text{(syst.)}\text{ fb}.
\end{equation}
This value agrees with theoretical predictions derived from the LUXqed photon parton distribution function framework~\cite{Manohar:2016njn,Manohar:2017eqh}, confirming the stability of the SM electroweak sector up to the multi-TeV scale and establishing a nearly background-free benchmark for high-luminosity runs.

Complementing central tracking vetos, modern runs deploy forward proton spectrometers to secure complete kinematic closure. The ATLAS Forward Proton (AFP)~\cite{ATLAS:2021kxv} and CMS-TOTEM Precision Proton Spectrometer (PPS)~\cite{CMS:2020pni} utilize Roman Pot detector arrays positioned approximately $200\text{--}220\text{ m}$ downstream from the central interaction points. 

These spectrometers detect intact scattered elastic protons that have lost a small fraction of their initial longitudinal momentum ($\xi_{1,2}$). By measuring $\xi_1$ and $\xi_2$ for the two escaping protons, the invariant mass $M_{\gamma\gamma} = \sqrt{s\xi_1\xi_2}$ and rapidity $y_{\gamma\gamma} = \frac{1}{2}\ln(\xi_1/\xi_2)$ of the interacting two-photon system are determined directly from beam kinematics (see Section~\ref{sec:proton_tagging}). Matching these forward proton variables with the reconstructed central dilepton system provides a stringent kinematic constraint~\cite{Pierzchala:2008xc}, enabling nearly background-free measurements in high-luminosity operations.

\section{Theoretical Modeling}
\label{subsec:modeling}

\subsection{Theoretical Modeling of Proton Dissociation}
\label{subsec:proton_dissociation}

Although the intact elastic scattering mode  Eq.~\ref{eq:signal_topology} preserves the structural bounds of both interacting hadrons, the single-dissociative 
\begin{equation}
\label{eq:single}
pp \to p W^+W^- X
\end{equation}
and double-dissociative 
\begin{equation}
\label{eq:double}
pp \to X W^+W^- X
\end{equation}
production topologies add considerable theoretical complexity.  These inelastic components depend heavily on the low-momentum transfer (low-$Q^2$) transition region. Under typical baseline experimental acceptance constraints, they enhance the total signal yield by a factor of 4 to 5 relative to the pure exclusive cross-section baseline~\cite{Harland-Lang:2020veo}.

\subsubsection{The Structure-Function Formulation}

Advanced event modeling describes the breakdown of the proton by shifting from the simplified collinear Equivalent Photon Approximation into the modern \textit{Structure-Function 
approach}~\cite{Harland-Lang:2020veo,DaSilveira:2014mda,Manko:2016lepton}. 
This framework determines the inelastic photon flux radiated by a dissociating proton through an integration over the inelastic electromagnetic structure functions $F_2(z, Q^2)$ and $F_L(z, Q^2)$:
\begin{equation}
\label{eq:dissociative_flux}
x\gamma_{\text{diss}}(x, \mu^2) = \frac{\alpha_{\text{em}}}{2\pi} \int_{M_{\text{min}}^2}^{M_{\text{max}}^2} \frac{M_X^2}{M_X^2 - m_p^2} \int_{Q_{\text{min}}^2}^{Q_{\text{max}}^2} \frac{dQ^2}{Q^2} \left[ \left(1 - \frac{x}{z}\right) F_2(z, Q^2) + \frac{x^2}{2z^2} F_L(z, Q^2) \right]
\end{equation}
where:
$M_X$ signifies the invariant mass of the fragmented hadronic system ($X$),
$z$ parameterizes the fractional longitudinal momentum transfer, defined via $z = x \cdot \left(1 + \frac{M_X^2 - m_p^2}{Q^2}\right)^{-1}$,
$Q^2$ represents the absolute virtuality of the exchanged photon vector ($Q^2 = -q^2$).

\subsubsection{Regime Division and Modeling Packages}

To achieve high-accuracy cross-section matrices, generators like \textsc{SuperChic~4} partition the phase-space integration of Eq.~(\ref{eq:dissociative_flux}) into two distinct kinematic domains governed by the mass invariant of the dissociating system ($M_X$):

\textit{Low-Mass Resonant Region ($M_X < 3.5\text{ GeV}$):} The target nucleon excites into discrete, low-mass baryonic resonances (e.g., $N^*$ and $\Delta$ states). Modeling in this regime incorporates specialized fits to electron-proton fixed-target scattering data, such as the Christy-Bosted parameterization structure~\cite{Christy:2007cb}, to capture the non-perturbative resonance form factors.

\textit{High-Mass Continuum Region ($M_X > 3.5\text{ GeV}$):} The interaction proceeds via Deep Inelastic Scattering (DIS). The structure functions are calculated directly by evaluating global perturbative parton distributions (such as \texttt{NNPDF} or \texttt{PDF4LHC}) evolving through standard DGLAP loop equations~\cite{Altarelli:1977zs}.

\subsubsection{Electroweak Interferences and the Survival Factor Trap}

A significant theoretical complication in modeling dissociative events is that the interaction cannot be treated purely as a photon-photon scattering process ($\gamma\gamma \to W^+W^-$). In dissociative configurations, diagrams mediated by longitudinal $Z$ and $W$ bosons ($Z\gamma \to W^+W^-$ or $ZZ \to W^+W^-$) generate quantum-mechanical interference terms that remain non-vanishing at high center-of-mass energies ($\sqrt{\hat{s}}$)~\cite{Harland-Lang:2020veo}.

Furthermore, because the hadron dissociates, the spatial distribution of the participating partons shifts toward smaller impact parameters ($b$). This heavily suppresses the \textit{Soft Survival Probability} ($S^2_{\text{eik}}$), as closer spatial proximity elevates the likelihood of secondary strong interactions. Consequently, while the un-screened dissociative flux is large, the effective survival factor drops significantly below the elastic baseline ($\langle S^2_{\text{el}} \rangle \approx 0.75$ versus $\langle S^2_{\text{diss}} \rangle \approx 0.10\text{--}0.20$), introducing strong event-by-event kinematic correlations that modify the final lepton angular distributions.

\subsection{Theoretical Modeling of the Elastic Mode}
\label{subsec:elastic_mode}

The elastic mode ($\gamma\gamma \to W^+W^-$),  or exclusive production, represents the cleanest kinematic channel. Here, both colliding protons survive the electromagnetic exchange completely intact ($pp \to p W^+W^- p$).  This purely electroweak mechanism provides a clean benchmark for testing the self-interactions of the SM gauge bosons.

\subsubsection{The Budnev Elastic Flux and Proton Form Factors}

Within the classic Equivalent Photon Approximation (EPA) framework, the elastic photon flux $n_{\text{el}}(x)$ generated by an ultra-relativistic proton is derived using the foundational Budnev representation~\cite{Budnev:1975po}:
\begin{equation}
\label{eq:elastic_flux}
n_{\text{el}}(x) = \frac{\alpha_{\text{em}}}{\pi x} \int_{Q_{\text{min}}^2}^{\infty} \frac{dQ^2}{Q^2} \left[ \left(1 - x\right)\left(1 - \frac{Q_{\text{min}}^2}{Q^2}\right) F_E(Q^2) + \frac{x^2}{2} F_M(Q^2) \right]
\end{equation}
where $x$ represents the fraction of the proton longitudinal momentum transferred to the photon, and $Q^2$ denotes the absolute photon virtuality. The lower limit of integration is bounded by the kinematics of the scatter: $Q_{\text{min}}^2 = \frac{x^2 m_p^2}{1-x}$. The expressions $F_E(Q^2)$ and $F_M(Q^2)$ are constructed from the standard elastic electric ($G_E$) and magnetic ($G_M$) Sachs form factors~\cite{Sachs:1962zzc}:
\begin{equation}
\label{eq:fe_fm_defs}
F_E(Q^2) = \frac{G_E^2(Q^2) + \frac{Q^2}{4m_p^2}G_M^2(Q^2)}{1 + \frac{Q^2}{4m_p^2}}, \quad F_M(Q^2) = G_M^2(Q^2)
\end{equation}

State-of-the-art architectures parameterize these variables using the standard electromagnetic dipole approximation with an empirical scale factor of $m_0^2 = 0.71\text{ GeV}^2$:
\begin{equation}
\label{eq:dipole}
G_E(Q^2) = \left(1 + \frac{Q^2}{m_0^2}\right)^{-2}, \quad G_M(Q^2) = \mu_p G_E(Q^2)
\end{equation}
where $\mu_p \approx 2.79$ represents the magnetic moment of the proton.  This dipole behavior suppresses high virtualities ($Q^2 \lesssim 0.1\text{ GeV}^2$), justifying the treatment of the exchanged photon fields as  quasi-real.

\subsubsection{LUXqed Elastic Refinements}

Modern high-precision frameworks replace legacy models by embedding the elastic contribution directly into unified parton distribution functions via the 
\textit{LUXqed formulation}~\cite{Manohar:2016njn}. 
The elastic component $\Delta\gamma_{\text{elastic}}$ from Eq.~(\ref{eq:luxqed_pdf}) is isolated as an explicit function of the elastic form factors:
\begin{equation}
\label{eq:luxqed_elastic}
\Delta\gamma_{\text{elastic}}(x, \mu^2) = \frac{\alpha_{\text{em}}}{\pi x} \int_{\frac{x^2 m_p^2}{1-x}}^{\mu^2} \frac{dQ^2}{Q^2} \left[ \left(1 - x + \frac{x^2}{2}\right) F_E(Q^2) - \frac{x^2}{2} F_M(Q^2) \right] (1 - \mathcal{O}(Q^2/\mu^2))
\end{equation}

This approach absorbs the non-perturbative elastic boundary states into global PDF evolution algorithms, reducing the core theoretical flux uncertainty for the exclusive elastic channel to under $\sim 1\%$.

\subsubsection{Soft Survival Probabilities and Cross-Section Numerical Values}

The primary theoretical correction to the bare elastic cross-section involves the soft survival probability factor ($S^2_{\text{eik}}$). Because exclusive elastic production requires the interacting hadrons to pass each other without inducing secondary soft hadronic color exchanges or multi-parton interactions, the bare cross-section must be dynamically penalized based on the spatial overlap profile. 

For the elastic mode at $\sqrt{s}=13\text{ TeV}$, the average screening effect acts as a relatively uniform suppressive shift:
\begin{equation}
\label{eq:elastic_survival_average}
\langle S^2_{\text{eik, elastic}} \rangle \approx 0.70 \text{--} 0.75
\end{equation}

This dynamic suppression reduces the bare SM elastic fiducial cross-section down to the current state-of-the-art prediction of $\sigma_{\text{el}} = 0.71 \pm 0.02\text{ fb}$ implemented inside \textsc{SuperChic~4}~\cite{Harland-Lang:2020veo}.
This value acts as the foundational baseline against which high-mass anomalous coupling enhancements are calculated.

\subsection{Disentangling Elastic and Dissociative Mode Contributions}
\label{subsec:disentangling_modes}

A core experimental challenge when evaluating $\gamma\gamma \rightarrow W^+W^-$ production at the LHC centers on separating the distinct photon-induced generation channels. Because the exclusive elastic mode ($pp \rightarrow p W^+W^- p$) and the single or double proton-dissociative pathways ($pp \rightarrow p^{(*)} W^+W^- X$) transition into identical central dilepton final states ($e^\pm\mu^\mp\nu\bar{\nu}$),  specialized data-driven extraction methods are required.

\subsubsection{Track-Multiplicity Templates and Veto Isolation}

When downstream forward proton spectrometers are unavailable or inactive, separating these modes relies on performing a profile likelihood template fit configured over the low-track-multiplicity spectrum ($n_{\text{tracks}}$):

\textit{Elastic Templates:} Extracted directly from pure exclusive simulation models (such as \textsc{SuperChic}), manifesting as a sharp, delta-like distribution isolated completely within the $n_{\text{tracks}} = 0$ bin.

{\textit{Dissociative Templates:}} 
Modeled via specialized forward hadronization toolchains. Because the fragmented protons eject soft, low-angle hadronic debris ($X$) inside the tracker volume, their track profiles are distributed broadly across the $1 \le n_{\text{tracks}} \le 4$ bins.

By evaluating the total track distribution at the primary collision vertex  using a soft-track threshold of 
$p_{\text{T}}^{\text{track}} > 500\text{ MeV}$, the respective process contributions can be decoupled with high confidence.

\subsubsection{Extracted Mode Cross-Sections at 13~TeV}

The distinct cross-section parameters extracted from the LHC Run 2 data samples highlight the varying sensitivities of the tracker-isolation veto and direct forward spectrometer tagging strategies.

{\textit{ATLAS Extraction (Central Track-Veto Analysis):}}
By fitting track-multiplicity templates to collider data, the ATLAS Collaboration separated the overall observed signal into independent, model-unbiased  categories~\cite{Aad:2020iws}.  The resulting extracted fiducial cross-sections at $\sqrt{s}=13\text{ TeV}$ were measured as:
\begin{equation}
\label{eq:atlas_elastic_yield}
    \sigma_{\text{fid, el}}^{\text{ATLAS}} = 0.89 \pm 0.15 \, \text{(stat.)} \pm 0.10 \, \text{(syst.)} \, \text{fb}
\end{equation}
\begin{equation}
\label{eq:atlas_diss_yield}
    \sigma_{\text{fid, diss}}^{\text{ATLAS}} = 2.24 \pm 0.28 \, \text{(stat.)} \pm 0.22 \, \text{(syst.)} \, \text{fb}
\end{equation}

These distinct evaluations verify that dissociative production accounts for approximately $70\%$ of the total inclusive photon-induced signal yield. Both values demonstrate close compatibility with state-of-the-art \textsc{SuperChic~4} predictions ($\sigma_{\text{el}}^{\text{theory}} = 0.71 \pm 0.02\text{ fb}$ and $\sigma_{\text{diss}}^{\text{theory}} = 1.63 \pm 0.25\text{ fb}$).

{\textit{CMS Extraction (Forward Proton Tagged Analysis):}}
Conversely, the CMS Collaboration isolated the channels mechanically by operating the CMS-TOTEM Precision Proton Spectrometer (PPS)~\cite{CMS:2022gwa}. This instrumental technique distinguishes the production modes based on the physical detection of surviving protons:
{\textit{Pure Elastic Mode:}}
 Enforced by requiring a double-proton coincidence tag, where both downstream Roman Pot tracking arms register a scattered proton 
 consistent with the kinematics of the central dilepton and missing transverse momentum system ($M_{\gamma\gamma} \ge m_{e\mu}$).
{\textit{Single-Dissociative Mode:}}
 Isolated through single-proton tagging conditions, where an intact proton is registered on only one downstream side, while the opposite-side hadron undergoes deep inelastic fragmentation ($X$).

Although the double-proton-tagged elastic channel is highly restricted by the geometric acceptance boundaries of the spectrometers ($0.02 < \xi < 0.20$), the resulting signal purity approaches $\sim 99\%$. This completely bypasses the model-dependent systematic uncertainties linked to track-veto efficiency corrections, 
providing a model-independent environment for measuring pure elastic scattering amplitudes.

\subsection{Fiducial Matrix of Production Channels}
\label{subsec:fiducial_matrix_channels}

To resolve the internal structure of the proton-dissociative continuum, Table~\ref{tab:channels_matrix_comparison} contrasts the elastic ($pp \rightarrow p W^+W^- p$) and proton-dissociative ($pp \rightarrow p^{(*)} W^+W^- X$) fiducial cross-section components alongside their experimental extraction strategies at $\sqrt{s} = 13\text{ TeV}$. The physical parameters highlighted in Table~\ref{tab:channels_matrix_comparison} illustrate the structural trade-offs governing the analysis: while the inclusive dissociative pathway undergoes heavy suppressive penalties via low average soft survival probabilities ($\langle S^2_{\text{diss}} \rangle \sim 0.15$) due to small transverse impact parameters, the central track-veto selection ($n_{\text{tracks}} = 0$) isolates the peripheral low-mass tail where the effective fiducial survival factor remains significantly higher ($S^2_{\text{fid}} \approx 0.72$).

\begin{table}[htbp]
\caption{Fiducial parameters, cross-sections ($\sigma_{\text{fid}}$), and detection strategies separating the elastic and dissociative $\gamma\gamma \rightarrow W^+W^-$ modes at $\sqrt{s} = 13\text{ TeV}$.}
\label{tab:channels_matrix_comparison}
\begin{adjustwidth}{-\extralength}{0cm}
\footnotesize
\newcolumntype{L}{>{\raggedright\arraybackslash}X}
\begin{tabularx}{\fulllength}{@{}l L L L c@{}}
\toprule
\textit{Production Mode} & 
\textit{Theory $\sigma_{\text{fid}}^{\text{SM}}$}~\cite{Harland-Lang:2020veo,DaSilveira:2014mda} & 
\textit{ATLAS Measured} $\sigma_{\text{fid}}^{\text{obs}}$~\cite{Aad:2020iws} &
\textit{CMS Strategy}~\cite{CMS:2022gwa,CMS-SMP-24-019} & 
\textit{Average $\langle S^2_{\text{eik}} \rangle$}~\cite{Khoze:2013uia,Khoze:2021gsc} \\
\midrule
\textit{Exclusive / Elastic} & $0.71 \pm 0.02\text{ fb}$ & $0.89 \pm 0.15\,\text{(stat.)}$ & \textit{Double-Proton Coincidence} & $0.70\text{--}0.75$ \\
($pp \rightarrow p W^+W^- p$) & (\textsc{SuperChic 4}~\cite{Harland-Lang:2020veo}) & $\pm \, 0.10\,\text{(syst.) fb}$ & Symmetric Roman Pot arms & \\
\midrule
\textit{Proton Dissociative} & $1.63 \pm 0.25\text{ fb}$ & $2.24 \pm 0.28\,\text{(stat.)}$ & \textit{Single-Proton Tag / Veto} & $0.10\text{--}0.20$ \\
($pp \rightarrow p^{(*)} W^+W^- X$) 
& (\textsc{SuperChic 4}~\cite{Harland-Lang:2020veo}) 
& $\pm \, 0.22\,\text{(syst.) fb}$ & Unilateral tag + continuum $X$ & \\
\midrule
\midrule
\textit{Total Combined} & 
$2.34 \pm 0.27\text{ fb}$ & 
$\mathbf{3.13 \pm 0.31\,\text{(stat.)}}$ & 
\textit{Inclusive Photon Fusion} & 
$\sim 0.30$ \\
& & $\mathbf{\pm \, 0.28\,\text{(syst.) fb}}$ & 
Excludes background at $>5\sigma$ & (Weighted) \\
\bottomrule
\end{tabularx}
\end{adjustwidth}
\end{table}

\subsection{MadGraph5\_aMC@NLO Cross-Section Predictions}
\label{subsec:madgraph_predictions}

While frameworks like \textsc{SuperChic} excel at modeling pure exclusive configurations incorporating spatial survival factors, \linebreak
\textsc{MadGraph5\_aMC@NLO}~\cite{Alwall:2014hca} serves as the benchmark automated multi-leg matrix element engine for evaluating complex Next-to-Leading Order (NLO) corrections~\cite{Frederix:2018gpf} and arbitrary dimension-8 BSM operators~\cite{Degrande:2020evl}. 

\subsubsection{Standard Model Bare Baseline Calculations}

In the pure SM sector, evaluating the collinear photon-fusion matrix elements inside \textsc{MadGraph5} at Next-to-Leading Order (NLO) accuracy in the electroweak sector---using automated virtual loop infrastructure~\cite{Hirschi:2011pa} and dedicated one-loop analytical evaluations~\cite{Manko:2020ww,Manko:2018ww_nlo}---dynamically accounts for virtual loops and real photon emissions, incorporating the threshold damping of negative Electroweak Sudakov Logarithms at high invariant masses ($M_{\text{WW}}$)~\cite{Denner:2000jv,Bierweiler:2012kw}. Because bare parton-level \textsc{MadGraph5} calculations do not natively incorporate non-perturbative soft survival probability suppression factors ($S^2_{\text{eik}}$), matching the experimental zero-track vertex topology requires re-weighting by an impact-parameter-dependent eikonal screening factor ($\langle S^2_{\text{el}} \rangle \sim 0.72$)~\cite{Khoze:2013uia}, bringing the elastic baseline into alignment with the \textsc{SuperChic~4} benchmark ($0.71 \pm 0.02\text{ fb}$).

\subsubsection{BSM Tail Inflation and Operator Yields}

The primary utility of the \textsc{MadGraph5\_aMC@NLO} architecture in this channel is modeling anomalous Quartic Gauge Couplings (aQGCs) parameterized via dimension-8 Wilson coefficients ($f_i/\Lambda^4$) within the standard SMEFT paradigm~\cite{Brivio:2017btx}. Because the leading dimension-8 tensor amplitudes scale as $\mathcal{M}_{\text{BSM}} \propto \hat{s}^2$,  the differential cross-section on the high invariant mass tails rises unphysically as a cubic function of the center-of-mass energy ($\sigma_{\text{EFT}} \propto \hat{s}^3$).

In particular, tensor operators ($\mathcal{O}_{T,i}$) induce substantially steeper high-energy cross-section growth than mixed Higgs-gauge operators ($\mathcal{O}_{M,i}$) before explicit unitarization damping is enforced~\cite{Garcia-Canal:2014mva}. This enhanced sensitivity in the multi-TeV tail explains why experimental collaborations deploy \textsc{MadGraph5}-generated signal templates inside their profile likelihood grids to extract stringent constraints on dimension-8 BSM interactions.

\section{Physics Mechanism \& Production Modes}
\label{sec:mechanism}

Ultra-relativistic proton beams at the LHC generate intense virtual electromagnetic fields. Within the {Equivalent Photon Approximation (EPA)}, these fields are parameterized as collinear spectrum distributions of quasi-real photons~\cite{Budnev:1975po,vonWeizsacker:1934nji}.

\begin{figure}[H]
\centering
\begin{tabular}{ccc}
    \includegraphics[width=0.29\textwidth]{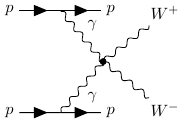} &
    \includegraphics[width=0.29\textwidth]{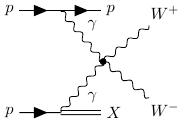} &
    \includegraphics[width=0.29\textwidth]{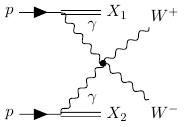} \\
    \shortstack{(\textbf{a}) Pure elastic\\($pp\rightarrow pW^+W^-p$)} & 
    \shortstack{(\textbf{b}) Single dissociation\\($pp\rightarrow pW^+W^-X$)} & 
    \shortstack{(\textbf{c}) Double dissociation\\($pp\rightarrow X_1W^+W^-X_2$)}
\end{tabular}
\caption{Production topologies for $\gamma\gamma \rightarrow W^+W^-$ mediated by the quartic $\gamma\gamma WW$ contact vertex (sensitive to aQGCs, in contrast to the $t$-channel $W$-exchange diagram in Figure~\ref{fig:smeft_diagrams}a): (\textbf{a}) pure elastic scattering ($pp \rightarrow pW^+W^-p$) with both protons remaining intact, (\textbf{b}) single-proton dissociation ($pp \rightarrow pW^+W^-X$) yielding one intact proton and one diffractive remnant $X$, and (\textbf{c}) double-proton dissociation ($pp \rightarrow X_1W^+W^-X_2$) forming two forward fragmentation systems $X_1$ and $X_2$.}
\label{fig:production_topologies_all}
\end{figure}

\noindent\textbf{Exclusive / Elastic Mode ($pp \rightarrow pW^+W^-p$):} Both scattered protons preserve their structural identity after coherent photon emission, deflecting at micro-radian forward angles with virtually zero hadronic activity in the central detector (Fig.~\ref{fig:production_topologies_all}a). 

\noindent\textbf{Single-Dissociative Mode ($pp \rightarrow pW^+W^-X$):} One parent proton remains intact and can be intercepted by downstream Roman Pot spectrometers, whereas the companion proton undergoes resonant excitation or deep inelastic fragmentation into a forward remnant $X$ (Fig.~\ref{fig:production_topologies_all}b). 

\noindent\textbf{Double-Dissociative Mode ($pp \rightarrow X_1W^+W^-X_2$):} Both colliding protons break apart into forward hadronic systems $X_1$ and $X_2$, producing soft diffractive debris in the forward and central tracker regions (Fig.~\ref{fig:production_topologies_all}c).

\subsection{Fiducial Selection and Kinematic Cuts}
\label{subsec:cuts_table}

Stringent acceptance cuts are deployed by both multi-purpose collaborations to isolate the rare electroweak $\gamma\gamma \rightarrow W^+W^- \rightarrow e^\pm\mu^\mp\nu\bar{\nu}$ transitions from substantial backgrounds, such as inclusive gauge-boson pairs, top-quark pairs ($t\bar{t}$), and resonant Drell-Yan events~\cite{Aad:2020iws,CMS:2022gwa}.  The core criterion used to suppress strong-interaction pile-up profiles is the \textit{charged-particle track veto} constraint ($n_{\text{tracks}} = 0$). This tracking restriction enforces complete isolation by requiring that zero extra reconstructed tracks be linked to the primary dilepton decay vertex within a localized tracking cylinder.

Table~\ref{tab:selection_criteria} itemizes the specific selection variables for transverse momentum  ($p_{\text{T}}$) pseudorapidity  ($|\eta|$),  invariant mass ($m_{e\mu}$), and hadronic vertex containment used across the 13~TeV analysis runs.

\begin{table}[htb!]
\caption{Fiducial phase-space and object reconstruction constraints for $\gamma\gamma \rightarrow W^+W^-$ selections in the different-flavor leptonic channel ($e^\pm\mu^\mp$) at $\sqrt{s}=13\text{ TeV}$.}
\label{tab:selection_criteria}
\begin{adjustwidth}{-\extralength}{0cm}
\footnotesize
\newcolumntype{C}{>{\centering\arraybackslash}X}
\begin{tabularx}{\fulllength}{@{}l C C@{}}
\toprule
\textit{Kinematic Parameter} & \textit{ATLAS Selection}~\cite{Aad:2020iws} & \textit{CMS Selection}~\cite{CMS:2022gwa,CMS-SMP-24-019} \\
\midrule
Lepton Flavor Pairing & Opposite-sign, different-flavor ($e^\pm\mu^\mp$) & Opposite-sign, different-flavor ($e^\pm\mu^\mp$) \\
Leading Lepton $p_{\text{T}}$ & $> 27\text{ GeV}$ & $> 30\text{ GeV}$ \\
Sub-leading Lepton $p_{\text{T}}$ & $> 20\text{ GeV}$ & $> 20\text{ GeV}$ \\
Electron Pseudorapidity $|\eta_e|$ & $< 2.47$ (excl. $1.37 < |\eta| < 1.52$) & $< 2.4$ \\
Muon Pseudorapidity $|\eta_\mu|$ & $< 2.5$ & $< 2.4$ \\
Dilepton Invariant Mass $m_{e\mu}$ & $> 20\text{ GeV}$ & $> 20\text{ GeV}$ \\
Dilepton Transverse Momentum $p_{\text{T}}^{e\mu}$ & $> 30\text{ GeV}$ & $> 30\text{ GeV}$ \\
\midrule
\textit{Hadronic Isolation Constraints} & & \\
Central Track Veto Window & $|\Delta z_{\text{vtx}}| < 1.0\text{ mm}$ & $|\Delta z_{\text{vtx}}| < 2.0\text{ mm}$ \\
Track Veto Threshold ($p_{\text{T}}^{\text{track}}$) & $> 500\text{ MeV}$ & $> 400\text{ MeV}$ \\
Allowed Extra Tracks ($n_{\text{tracks}}$) & $0$ (Exclusive Mode) & $\le 10$ (Includes Dissociation) \\
Missing Transverse Momentum $p_{\text{T}}^{\text{miss}}$ & Multi-variate discriminant & $> 20\text{ GeV}$ \\
\bottomrule
\end{tabularx}
\end{adjustwidth}
\end{table}

The localized variations in vertex definitions ($\Delta z_{\text{vtx}}$ boundaries and soft-track  $p_{\text{T}}^{\text{track}}$ thresholds) reflect the specific detector designs, silicon pixel cluster strategies~\cite{ATLAS:2013vby}, and pile-up track association algorithms optimized by the respective tracking networks~\cite{CMS:2014mxa}.

\subsubsection{SuperChic 4 Framework}

The processing of SM signal cross-sections---incorporating exact multi-differential kinematics for both exclusive elastic channels and complex single/double proton-dissociative configurations---is handled through the \textsc{SuperChic~4} Monte Carlo matrix element package~\cite{Harland-Lang:2020veo}. The generator simulates distinct event properties using dedicated internal modules:
\begin{itemize}
    \item \textit{Photon Flux Integration:} Calculations rely on the structural \texttt{LUXqed\_plus\_PDF4LHC15\_nnlo} model set. This configuration extracts the collinear photon content of the proton while anchoring low-$Q^2$ parameters to electron-proton scattering profiles.
    \item \textit{Elastic Channel Treatment:} In purely exclusive interactions ($pp \rightarrow p W^+W^- p$), the proton emissions are weighted by precise electromagnetic form factors using the dipole approximation. This accurately tracks the trajectory of outgoing protons deflected at small angles.
    \item \textit{Proton Dissociation Handling:} For single- and double-dissociative states, the framework differentiates between low-mass and high-mass fragmentation. Low-mass baryonic resonances are generated using parameterized form factors, while high-mass continuum states are handled by passing parton configurations to \textsc{Pythia~8} for string hadronization.
    \item \textit{Survival Factor Grid:} The program avoids flat scaling penalties by applying kinematics-dependent soft survival weights ($S^2_{\text{eik}}$) evaluated point-by-point in the spatial impact parameter plane. This suppresses interactions at small impact parameters where hadronic overlap would otherwise initiate strong color exchanges.
\end{itemize}

\subsubsection{MadGraph5\_aMC@NLO Architecture}
\label{subsubsec:madgraph_arch}

For assessing BSM variations and computing arbitrary higher-dimensional operator matrices, experimental analyses utilize the multi-leg matrix element framework of \textsc{MadGraph5\_aMC@NLO}~\cite{Alwall:2014hca}. The associated simulation configuration implements several high-precision grid parameters:
\begin{itemize}
    \item \textit{UFO Model Framework:} Calculations import external Universal FeynRules Output (UFO) packages, specifically the canonical \texttt{SMEFTsim} framework template~\cite{Brivio:2017btx} or the dedicated \texttt{SM\_QuarticCH\_dim8} interaction matrix. These files introduce explicit tree-level vertices corresponding to dimension-8 mixed ($\mathcal{O}_{M,i}$) and tensor ($\mathcal{O}_{T,i}$) operators.
    \item \textit{Scale Configuration:} To stabilize cross-section calculations within high-energy tail regions, the grid applies dynamic renormalization ($\mu_R$) and factorization ($\mu_F$) scales. These parameters are hard-linked event-by-event to the invariant mass of the generated vector boson pair:
    \begin{equation}
        \mu_R = \mu_F = M_{WW} \equiv \sqrt{\hat{s}_{\gamma\gamma}}
    \end{equation}
    \item \textit{PDF Setup:} Parton densities are processed through the unified \texttt{LHAPDF6} computing interface~\cite{Buckley:2014ana}, which maps asymmetric collinear photon distributions to match high-energy kinematic configurations. Matrix element operations are evaluated up to Next-to-Leading Order (NLO) accuracy in the electroweak sector to mitigate unphysical cross-section inflation in the multi-TeV regime.
    \item \textit{Shower Matching and Decays:} The parton-level matrix elements are subsequently passed to \textsc{Pythia~8} via the standard Les Houches Accord (LHA) interface. Spin correlations and the corresponding leptonic decay chains of the vector bosons ($W^+W^- \rightarrow e^\pm\mu^\mp\nu\bar{\nu}$) are handled natively by \textsc{MadSpin} before launching the parton shower. This procedure ensures that isotropic decay approximations do not distort the sensitive angular distributions of the final-state leptons.
\end{itemize}

\subsubsection{Complementary Generators and Pile-up Mitigation Tools}

Alongside \textsc{SuperChic~4} and \textsc{MadGraph5\_aMC@NLO}, dedicated forward-physics generators such as \textsc{FPMC} (Forward Physics Monte Carlo)~\cite{Boonekamp:2011ky}  are utilized to benchmark elastic and diffractive photon fluxes and validate two-photon lepton-pair control distributions, while jet-clustering and pile-up area subtraction algorithms implemented in \textsc{FastJet}~\cite{Cacciari:2011ma} support calorimeter-level veto calibrations.

\subsection{Measured Cross-Sections and Signal Significance}
\label{subsec:measured_cross_sections}

Isolating the photon-induced $\gamma\gamma \rightarrow W^+W^-$ signal demands sophisticated profile likelihood ratio fits configured over the central track-multiplicity distribution ($n_{\text{tracks}}$). By fitting the highly populated zero-track signal bin simultaneously alongside high-track control channels, experimental analyses decouple the pure exclusive elastic component from single or double diffractive proton dissociation and inclusive background contamination.

The observation was reported by the ATLAS Collaboration utilizing the full Run 2 dataset, which corresponds to an integrated luminosity of $139\text{ fb}^{-1}$~\cite{Aad:2020iws}.  ATLAS isolated a clear statistical excess in the different-flavor leptonic decay mode ($e^\pm\mu^\mp$), reporting a formal observation of the process with an observed statistical significance of:
\begin{equation}
\label{eq:atlas_significance}
    \text{Significance}_{\text{ATLAS}} = 8.4\sigma \quad (\text{versus } 6.7\sigma \text{ expected})
\end{equation}
The corresponding fiducial cross-section for this photon-induced channel was extracted as:
\begin{equation}
\label{eq:atlas_cross_section}
    \sigma_{\text{fid}}^{\text{ATLAS}} = 3.13 \pm 0.31 \, \text{(stat.)} \pm 0.28 \, \text{(syst.)} \, \text{fb}
\end{equation}
This measurement demonstrates compatibility within $1.5\sigma$ with the SM expectations simulated via the \textsc{SuperChic} structure framework ($2.34 \pm 0.27\text{ fb}$), translating into an overall signal strength parameter of $\mu = 1.33 \pm 0.22$.

This moderate upward excess of approximately $1.5\text{--}2.0\sigma$ relative to baseline predictions is statistically consistent with the SM and arises primarily from theoretical uncertainties in modeling low-mass proton dissociation ($M_X < 3.5\text{ GeV}$), which accounts for roughly $70\%$ of the track-vetoed yield, as well as variations in the eikonal soft survival probability ($S^2_{\text{diss}}$) and non-negligible interference between elastic and dissociative  amplitudes~\cite{Harland-Lang:2020veo,Khoze:2021gsc}. 
Notably, in the subsequent Run~2 central track-veto analysis by the CMS Collaboration ($138\text{ fb}^{-1}$) employing updated photon-flux parameterizations within its dedicated fiducial phase space, the measured cross-section of $\sigma_{\text{fid}}^{\text{CMS}} = 3.96^{+0.53}_{-0.51}\text{ fb}$ closely matches the SM expectation of $3.87 \pm 0.77\text{ fb}$, yielding a signal strength of $\mu = 1.02^{+0.14}_{-0.13}$~\cite{CMS-SMP-24-019}.

In a parallel search program, the CMS Collaboration exploited its inner tracking layer in tandem with the CMS-TOTEM Precision Proton Spectrometer (PPS) to map high-mass production horizons reaching  $\sqrt{\hat{s}_{\gamma\gamma}} > 1\text{ TeV}$~\cite{CMS:2022gwa}.  By requiring a rigorous kinematic correlation between downstream tagged forward protons and central dilepton vertex properties, CMS achieved strong background suppression.

Although tracking constraints within the direct proton-tagged elastic channel remain fundamentally statistics-limited by the geometric acceptance boundaries of the Roman Pots, combining the tagged and untagged datasets yields total production cross-sections that match SM predictions. This inclusive photon-fusion phase space analysis  excludes the background-only hypothesis at a significance exceeding $5\sigma$.

The leading experimental limitations across both programs are no longer driven by statistical margins. Instead, the total uncertainty envelope is dominated by the following systematic variables:
\begin{itemize}
    \item \textit{Proton Dissociation Modeling ($\sim 7\%$):} The underlying theoretical systematic uncertainty that stems from factoring out the inelastic proton breakdown component when a direct forward proton tag is unavailable.
    \item \textit{Track Veto Efficiency ($\sim 5\%$):} Modeling the structural tracking performance under high pile-up density ($\langle\mu\rangle \sim 35$), specifically the probability of stray pile-up tracks migrating randomly into the vertex isolation window and falsely invalidating the exclusive veto.
    \item \textit{Luminosity and Trigger Calibration ($\sim 2\text{--}3\%$):} Standard systematic boundaries associated with the absolute scaling determination of the active beam-luminosity matrix profiles.
\end{itemize}

\subsection{Summary of Experimental Measurements}
\label{subsec:experimental_summary_table}

The experimental measurements of the $\gamma\gamma \rightarrow W^+W^-$ process have transitioned from early evidence benchmarks into definitive, high-significance observations. While both experiments target the identical different-flavor dilepton ($e^\pm\mu^\mp$) decay channel, specific variations in their published results stem from differences in integrated luminosities, tracking veto selections, and the deployment of downstream forward proton tagging spectrometers.

Table~\ref{tab:experimental_results_summary_matrix} presents a side-by-side comparative matrix of the core experimental parameters and measured values achieved by the ATLAS and CMS collaborations using LHC Run 2 datasets.

\begin{table}[htb!]
\caption{Summary of the latest experimental results, signal parameters, and dominant dimension-8 effective operator constraints for $\gamma\gamma \rightarrow W^+W^-$ at $\sqrt{s} = 13\text{ TeV}$.}
\label{tab:experimental_results_summary_matrix}
\begin{adjustwidth}{-\extralength}{0cm}
\footnotesize
\newcolumntype{C}{>{\centering\arraybackslash}X}
\begin{tabularx}{\fulllength}{@{}l C C@{}}
\toprule
\textit{Experimental Parameter} & \textit{ATLAS Collaboration}~\cite{Aad:2020iws} & \textit{CMS Collaboration}~\cite{CMS:2022gwa,CMS-SMP-24-019} \\
\midrule
Integrated Luminosity ($\mathcal{L}$) & $139\text{ fb}^{-1}$ & $138\text{ fb}^{-1}$ \\
Primary Tracking Signature & Central Track Veto ($n_{\text{tracks}} = 0$) & Central Track Veto~\cite{CMS-SMP-24-019} \& PPS Tagging~\cite{CMS:2022gwa} \\
Observed (Expected) Significance & $8.4\sigma$ ($6.7\sigma$) & $> 5.0\sigma$ (Track Veto~\cite{CMS-SMP-24-019}) \\
Measured Fiducial Cross-Section & $3.13 \pm 0.42\text{ fb}$~\cite{Aad:2020iws} & $3.96^{+0.53}_{-0.51}\text{ fb}$~\cite{CMS-SMP-24-019} \\
Signal Strength Parameter ($\mu$) & $1.33 \pm 0.22$ & $1.02^{+0.14}_{-0.13}$~\cite{CMS-SMP-24-019} \\
\midrule
\textit{Extracted 95\% C.L. Limits} & & \textit{(CMS-TOTEM PPS~\cite{CMS:2022gwa})} \\
$f_{M,0}/\Lambda^4$ ($\text{TeV}^{-4}$) & $[-1.5, \, 1.5] \times 10^{-1}$ & $[-0.6, \, 0.6] \times 10^{-1}$ \\
$f_{M,1}/\Lambda^4$ ($\text{TeV}^{-4}$) & $[-3.0, \, 3.0] \times 10^{-1}$ & $[-1.1, \, 1.1] \times 10^{-1}$ \\
$f_{T,0}/\Lambda^4$ ($\text{TeV}^{-4}$) & $[-1.2, \, 1.2] \times 10^{-2}$ & $[-0.5, \, 0.5] \times 10^{-2}$ \\
$f_{T,1}/\Lambda^4$ ($\text{TeV}^{-4}$) & $[-1.5, \, 1.5] \times 10^{-2}$ & $[-0.4, \, 0.4] \times 10^{-2}$ \\
\midrule
\textit{Dominant Systematic Limit} & Proton Dissociation Modeling ($\sim 7\%$) & Pile-Up Track Veto Efficiency ($\sim 5\%$) \\
\bottomrule
\end{tabularx}
\end{adjustwidth}
\end{table}

The experimental architectures outlined in Table~\ref{tab:experimental_results_summary_matrix} highlight the complementary strengths of the two research programs:
\begin{itemize}
    \item \textit{ATLAS Veto Strategy:} By optimizing a purely central tracker-isolated signal selection ($n_{\text{tracks}} = 0$), ATLAS maximized its geometric signal acceptance window. This optimization yielded a high-purity measurement of the total fiducial cross-section     with an observed significance of $8.4\sigma$.
    \item \textit{CMS Forward Tagging Strategy:} By leveraging the CMS-TOTEM Precision Proton Spectrometer (PPS) to directly register the intact scattered spectator protons, CMS accepted a reduced total event acceptance      in exchange for a high-purity signal region     at multi-TeV invariant masses. This specialized configuration allowed CMS to set tighter, world-leading 95\% C.L. constraints on the dimension-8 Wilson coefficients ($f_{M,i}$, $f_{T,i}$), suppressing the un-unitarized high-energy tails of anomalous couplings.
\end{itemize}

\subsection{Background Composition and Cross-Section Scale}
\label{subsec:background_composition_scale}

Disentangling the rare photon-induced $\gamma\gamma \rightarrow W^+W^-$ interaction demands precise mitigation strategies against massive, highly inclusive hadronic and electroweak background channels. The production cross-sections characterizing these background processes surpass the signal phase space by multiple orders of magnitude~\cite{Campbell:2017org}.

Table~\ref{tab:background_comparison_matrix} categorizes the dominant background contributors, detailing their typical production scales at $\sqrt{s} = 13\text{ TeV}$, distinctive central tracking footprints, and the primary experimental handles implemented to suppress them during final event isolation.

\begin{table}[htb!]
\caption{Comparison of the $\gamma\gamma \rightarrow W^+W^-$ signal process against primary inclusive background channels at $\sqrt{s}=13\text{ TeV}$.}
\label{tab:background_comparison_matrix}
\begin{adjustwidth}{-\extralength}{0cm}
\footnotesize
\newcolumntype{L}{>{\raggedright\arraybackslash}X}
\begin{tabularx}{\fulllength}{@{}>{\raggedright\arraybackslash}p{3.1cm} c L L@{}}
\toprule
\textit{Process} & \textit{Approx. Cross-Section ($\sigma$)} & \textit{Topological / Tracking Footprint} & \textit{Primary Experimental Suppression Handle} \\
\midrule
\textit{$\gamma\gamma \rightarrow W^+W^-$ (Signal)} & $\sim 2\text{--}4\text{ fb}$ (Fiducial) & Clean dilepton vertex, zero extra associated tracks ($n_{\text{tracks}}=0$), large $p_{\text{T}}^{\text{miss}}$. & \textit{Fiducial Signal Region Baseline} \\
\midrule
Inclusive $pp \rightarrow W^+W^-$ & $\sim 115\text{ pb}$ & High central track multiplicity from underlying event and initial-state QCD radiation~\cite{Ohnemus:1991kk}. & Central track-veto requirement ($n_{\text{tracks}}=0$). \\
\midrule
Top-Quark Pairs ($t\bar{t}$) & $\sim 830\text{ pb}$ & High track multiplicity, displaced secondary vertices from heavy-flavor $b$-jets. & Combined $b$-jet veto and $n_{\text{tracks}}=0$ vertex isolation. \\
\midrule
Drell--Yan ($Z/\gamma^* \rightarrow \tau^+\tau^-$) & $\sim 2\text{ nb}$ & Low track multiplicity, low $p_{\text{T}}^{\text{miss}}$, back-to-back leptons near the $Z$-boson mass. & Asymmetric lepton $p_{\text{T}}$ cuts, $p_{\text{T}}^{e\mu} > 30\text{ GeV}$, and $p_{\text{T}}^{\text{miss}}$ requirements. \\
\midrule
Drell--Yan ($Z/\gamma^* \rightarrow e^+e^- / \mu^+\mu^-$) & $\sim 6\text{ nb}$ & High-purity same-flavor leptons peaking at $m_{\ell\ell} = m_Z$, negligible true $p_{\text{T}}^{\text{miss}}$. & Strict different-flavor dilepton selection ($e^\pm\mu^\mp$). \\
\bottomrule
\end{tabularx}
\end{adjustwidth}
\end{table}

As illustrated by the kinematic scales compiled in Table~\ref{tab:background_comparison_matrix}, 
enforcing the central track-veto requirement provides the strongest background rejection, suppressing the dominant $t\bar{t}$ and inclusive $W^+W^-$ backgrounds by factors approaching $10^5$. Residual background allocations are subsequently evaluated via data-driven control regions using either isolated same-flavor dilepton control windows or non-zero extra track tracking bands ($n_{\text{tracks}} \in [1, 4]$).

\section{Sensitivity to New Physics (BSM)}
\label{sec:bsm}

Given that the tree-level $\gamma\gamma WW$ coupling is explicitly defined within the SM, this channel serves as a sensitive probe of anomalous quartic gauge couplings (aQGCs). The SM Effective Field Theory (SMEFT) provides a systematic framework to parameterize the low-energy indirect footprints of heavy, decoupled BSM sectors via an expansion of higher-dimensional operators~\cite{Buchmuller:1985jz,Grzadkowski:2010es}:
\begin{equation}
    \mathcal{L}_{\text{EFT}} = \mathcal{L}_{\text{SM}} + \sum_{j} \frac{f_j}{\Lambda^4} \mathcal{O}_j^{(8)}
\end{equation}
where $\Lambda$ signifies the characteristic mass cutoff scale of the new physics, and $f_j$ represents the corresponding dimensionless Wilson coefficients. 

\begin{figure}[H]
\centering
\begin{tabular}{cc}
    \includegraphics[width=0.35\textwidth]{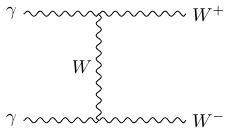} &
    \includegraphics[width=0.35\textwidth]{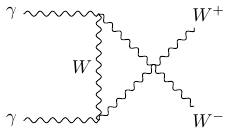} \\
    (\textbf{a}) $t$-channel $W$-boson exchange (SM) & 
    (\textbf{b}) $u$-channel $W$-boson exchange (SM) \\[0.35cm]
    \includegraphics[width=0.35\textwidth]{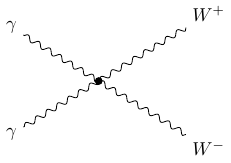} &
    \includegraphics[width=0.35\textwidth]{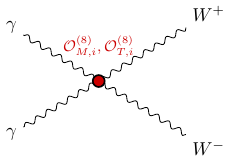} \\
    (\textbf{c}) Quartic $\gamma\gamma WW$ contact vertex (SM) & 
    (\textbf{d}) Anomalous quartic $\gamma\gamma WW$ vertex (SMEFT)
\end{tabular}
\caption{Tree-level Feynman diagrams contributing to $\gamma\gamma \rightarrow W^+W^-$ production: (\textbf{a}) $t$-channel $W$-boson exchange, (\textbf{b}) $u$-channel $W$-boson exchange, (\textbf{c}) Standard Model quartic $\gamma\gamma WW$ contact interaction required by gauge invariance, and (\textbf{d}) anomalous quartic gauge coupling (aQGC) contact interaction parameterized by dimension-8 SMEFT operators ($\mathcal{O}^{(8)}_{M,i}$, $\mathcal{O}^{(8)}_{T,i}$).}
\label{fig:smeft_diagrams}
\end{figure}

At tree level, the $\gamma\gamma \rightarrow W^+W^-$ scattering amplitude is governed by the coherent sum of $t$-channel and $u$-channel $W$-boson exchange diagrams together with the SM quartic $\gamma\gamma WW$ contact vertex, as illustrated in Figures~\ref{fig:smeft_diagrams}a--c. Exact gauge cancellations among these three contributions prevent unphysical high-energy growth of the cross-section. Heavy new-physics states integrated out above the cutoff scale $\Lambda$ induce additional contact interactions in the quartic $\gamma\gamma WW$ vertex (Figure~\ref{fig:smeft_diagrams}d), spoiling this delicate cancellation and generating a pronounced enhancement in the high-$M_{WW}$ tail.

When analyzing $\gamma\gamma \rightarrow W^+W^-$ production, these localized field alterations are conventionally grouped into three decoupled operator categories within the standard \textit{\'{E}boli basis}~\cite{Eboli:2006wa} depending on their specific field-strength configurations:
\begin{itemize}
    \item \textit{Scalar Operators ($\mathcal{O}_{S,i}$):} Built using covariant derivatives of the Higgs doublet field ($D_\mu \Phi$).
    \item \textit{Tensor Operators ($\mathcal{O}_{T,i}$):} Constructed exclusively from the electroweak field-strength tensors ($W_{\mu\nu}$, $B_{\mu\nu}$).
    \item \textit{Mixed Operators ($\mathcal{O}_{M,i}$):} Combining products of both Higgs doublets and field-strength components.
\end{itemize}

The mixed ($\mathcal{O}_{M,0}, \mathcal{O}_{M,1}, \mathcal{O}_{M,7}$) and tensor ($\mathcal{O}_{T,0}, \mathcal{O}_{T,1}, \mathcal{O}_{T,2}$) subsets (whose explicit Lorentz-invariant definitions are summarized in Appendix~\ref{appendix:tensors}) exhibit the highest sensitivity in this scattering channel. Any active BSM contributions modify the differential scattering amplitudes, inducing a characteristic cross-section enhancement localized at the high invariant mass tail ($M_{WW} \gg M_W$)~\cite{Belanger:1992qh}. Table~\ref{tab:aqgc_limits} parameterizes the observed 95\% Confidence Level (C.L.) statistical bounds extracted from these high-energy tails by the ATLAS~\cite{Aad:2020iws}  and CMS~\cite{CMS:2022gwa} collaborations using their respective Run 2 datasets.

\begin{table}[htb!]
\caption{Observed 95\% C.L. constraints on the dominant dimension-8 aQGC Wilson coefficients (expressed in units of $\text{TeV}^{-4}$) derived from $\gamma\gamma \rightarrow W^+W^-$ tail analyses at $\sqrt{s}=13\text{ TeV}$.}
\label{tab:aqgc_limits}
\begin{adjustwidth}{-\extralength}{0cm}
\footnotesize
\newcolumntype{C}{>{\centering\arraybackslash}X}
\begin{tabularx}{\fulllength}{@{}l C C@{}}
\toprule
\textit{Wilson Coefficient} & \textit{ATLAS Limits ($\text{TeV}^{-4}$)}~\cite{Aad:2020iws} & \textit{CMS Limits ($\text{TeV}^{-4}$)}~\cite{CMS:2022gwa} \\
\midrule
$f_{M,0}/\Lambda^4$ & $[-1.5, \, 1.5] \times 10^{-1}$ & $[-0.6, \, 0.6] \times 10^{-1}$ \\
$f_{M,1}/\Lambda^4$ & $[-3.0, \, 3.0] \times 10^{-1}$ & $[-1.1, \, 1.1] \times 10^{-1}$ \\
$f_{M,7}/\Lambda^4$ & $[-2.5, \, 2.5] \times 10^{-1}$ & $[-1.3, \, 1.3] \times 10^{-1}$ \\
\midrule
$f_{T,0}/\Lambda^4$ & $[-1.2, \, 1.2] \times 10^{-2}$ & $[-0.5, \, 0.5] \times 10^{-2}$ \\
$f_{T,1}/\Lambda^4$ & $[-1.5, \, 1.5] \times 10^{-2}$ & $[-0.4, \, 0.4] \times 10^{-2}$ \\
$f_{T,2}/\Lambda^4$ & $[-3.0, \, 3.0] \times 10^{-2}$ & $[-1.0, \, 1.0] \times 10^{-2}$ \\
\bottomrule
\end{tabularx}
\end{adjustwidth}
\end{table}

Because the un-unitarized EFT cross-section grows unphysically with the partonic center-of-mass energy ($\sigma \propto \hat{s}^3$), these numerical bounds are extracted by either restricting the statistical fit to a parabolic likelihood profile or implementing an explicit unitarization scheme, such as the K-matrix unitarization model~\cite{Alboteanu:2008my,Perez:2018zbi}. This procedure ensures that the extracted constraints remain physically consistent and do not violate partial-wave unitarity bounds below the cutoff scale $\Lambda$ where the effective field theory breaks down.

\begin{figure}[H]
\centering
\begin{tabular}{cc}
    \includegraphics[width=0.47\textwidth]{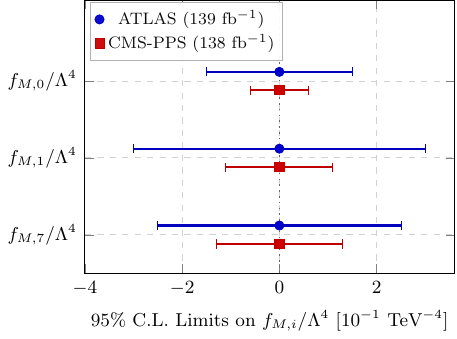} &
    \includegraphics[width=0.47\textwidth]{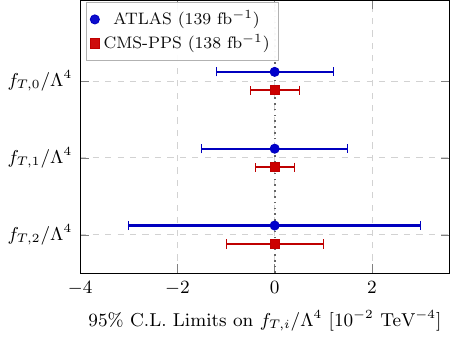} \\
    (\textbf{a}) Mixed operators ($\mathcal{O}_{M,i}$) & 
    (\textbf{b}) Tensor operators ($\mathcal{O}_{T,i}$)
\end{tabular}
\caption{Comparison of observed 95\% C.L. constraints on the dominant dimension-8 aQGC Wilson coefficients for (\textbf{a}) mixed operators ($f_{M,0}/\Lambda^4$, $f_{M,1}/\Lambda^4$, $f_{M,7}/\Lambda^4$) and (\textbf{b}) tensor operators ($f_{T,0}/\Lambda^4$, $f_{T,1}/\Lambda^4$, $f_{T,2}/\Lambda^4$) obtained by the ATLAS central track-veto analysis~\cite{Aad:2020iws} and the CMS-TOTEM PPS forward proton-tagged search~\cite{CMS:2022gwa} at $\sqrt{s} = 13\text{ TeV}$.}
\label{fig:aqgc_limits_plot}
\end{figure}

A direct visual comparison of the observed 95\% C.L. exclusion intervals for both the mixed ($f_{M,0}/\Lambda^4$, $f_{M,1}/\Lambda^4$, $f_{M,7}/\Lambda^4$) and tensor ($f_{T,0}/\Lambda^4$, $f_{T,1}/\Lambda^4$, $f_{T,2}/\Lambda^4$) dimension-8 operators is presented in Figures~\ref{fig:aqgc_limits_plot}a  and~\ref{fig:aqgc_limits_plot}b. As evident from Table~\ref{tab:aqgc_limits} and Fig.~\ref{fig:aqgc_limits_plot}, direct forward proton tagging with the CMS-TOTEM PPS spectrometers tightens the experimental bounds by a factor of two to three across both operator classes relative to the untagged central track-veto analysis, owing to the direct kinematic reconstruction of the high-mass two-photon tail  ($\sqrt{\hat{s}_{\gamma\gamma}} > 1\text{ TeV}$)  and the suppression of dissociative backgrounds.

Furthermore, incorporating exact next-to-leading-order (NLO) electroweak radiative corrections is essential for obtaining reliable sensitivity projections on dimension-8 operators~\cite{Manko:2020ww, Manko:2018ww_nlo, Denner:2000jv, Chiesa:2019nqb}. Because uncorrected leading-order (LO) EPA calculations overestimate differential cross-section tails at high invariant masses ($M_{WW} \gg M_W$), virtual one-loop radiative damping suppresses this artificial high-energy growth and tightens the expected 95\% C.L. exclusion intervals by approximately $16\%\text{--}19\%$.

\section{Forward Proton Tagging}
\label{sec:proton_tagging}

To separate the photon-fusion signal from inclusive background processes such as resonant Drell--Yan, top-quark pair production ($t\bar{t}$), and inclusive $W^+W^-$ production, experimental analyses employ dedicated forward instrumentation. Specialized forward proton spectrometers are positioned hundreds of meters downstream from the primary interaction vertices along the LHC beam line:
\begin{itemize}
    \item \textit{AFP} (ATLAS Forward Proton)~\cite{ATLAS:2020gzz}, stationed at distances of $\pm 205\text{ m}$ and $\pm 217\text{ m}$ from Interaction Point 1 (IP1).
    \item \textit{PPS} (CMS-TOTEM Precision Proton Spectrometer)~\cite{CMS:2022gwa}, stationed at distances of $\pm 210\text{ m}$ and $\pm 220\text{ m}$ from Interaction Point 5 (IP5).
\end{itemize}

These tracking systems utilize movable vacuum vessel assemblies known as \textit{Roman Pots}~\cite{RomanPot:1973}, which position 3D silicon pixel tracking sensors and fast Cherenkov time-of-flight timing detectors within a few millimeters of the high-intensity LHC beam core~\cite{PPS:Detector,AFP:3D}. Reconstructing the trajectories of intact scattered protons allows the fractional longitudinal momentum loss, $\xi$ (also denoted as $x_F$), to be measured on an event-by-event basis:
\begin{equation}
\label{eq:xi_definition}
\xi_{1,2} = \frac{E_{\text{beam}} - E'_{1,2}}{E_{\text{beam}}},
\end{equation}
where $E_{\text{beam}}$ is the nominal energy of the colliding proton beam ($6.5\text{ TeV}$ in Run~2 or $6.8\text{--}7.0\text{ TeV}$ in Run~3 and HL-LHC), and $E'_{1,2}$ denotes the measured energy of the deflected forward protons.

Because the kinematics of the quasi-real photons are directly determined by the momentum lost by the radiating protons, the central $W^+W^-$ final state is tightly constrained by forward track measurements through \textit{kinematic matching}. Comparing the invariant mass ($M_{\gamma\gamma}$) and rapidity ($y_{\gamma\gamma}$) of the two-photon system with the reconstructed central dilepton system yields:
\begin{equation}
\label{eq:mass_match}
M_{\gamma\gamma} = 2 E_{\text{beam}} \sqrt{\xi_1 \xi_2} = \sqrt{s\xi_1\xi_2} \equiv M_{WW\text{-vertex}},
\end{equation}
\begin{equation}
\label{eq:rapidity_match}
y_{\gamma\gamma} = \frac{1}{2} \ln\left(\frac{\xi_1}{\xi_2}\right) \equiv y_{WW\text{-vertex}}.
\end{equation}
Within the geometric and beam-optics acceptance of the Roman Pot stations ($0.02 \lesssim \xi \lesssim 0.20$), enforcing these double-differential correlation constraints suppresses multi-parton pile-up backgrounds by several orders of magnitude and isolates the pure elastic $\gamma\gamma \rightarrow W^+W^-$ channel with full kinematic closure despite the presence of undetected neutrinos ($\nu\bar{\nu}$).

\section{Discussion}
\label{sec:discussion}

The observation of $\gamma\gamma \rightarrow W^+W^-$ production at the LHC extends the physics reach of hadron colliders, demonstrating that the LHC can operate effectively as a high-energy photon-photon collider within a high-luminosity hadronic environment. Nevertheless, translating these measurements into precision tests of the SM and model-independent constraints on new physics requires addressing several interrelated theoretical and instrumental challenges.

\subsection{Theoretical Uncertainties in Proton Dissociation}

In contrast to the purely elastic channel ($pp \rightarrow p W^+W^- p$), whose photon flux is constrained to sub-percent precision by the data-driven LUXqed formalism, single- and double-proton dissociative pathways introduce substantial theoretical uncertainties. Modeling the transition from low-mass baryonic excitations ($N^*$, $\Delta$ for $M_X < 3.5\text{ GeV}$) to the deep inelastic scattering continuum relies on phenomenological structure functions evaluated at low photon virtualities ($Q^2$), where perturbative QCD descriptions break down.
\begin{itemize}
    \item \textit{Quantum Interference and Electroweak Subprocesses:} At the amplitude level, quantum-mechanical phase interference between elastic and dissociative pathways, as well as sub-leading contributions from longitudinal $Z/\gamma$ and $W$-boson exchanges at high invariant masses, introduces non-trivial model dependencies into simulated signal templates.
    \item \textit{Data-Driven Flux Calibration:} To mitigate these modeling ambiguities, experimental analyses employ high-statistics control regions enriched in exclusive and semi-exclusive dilepton production  ($\gamma\gamma \rightarrow e^+e^- / \mu^+\mu^-$)~\cite{Manko:2016lepton}.
    \item \textit{Irreducible Exclusive Backgrounds:} Under central track-veto selections ($n_{\text{tracks}} = 0$), exclusive two-photon $\tau$-pair production ($\gamma\gamma \rightarrow \tau^+\tau^- \rightarrow e^\pm\mu^\mp + 4\nu$) constitutes an irreducible electroweak background with an identical vertex topology. Suppressing this contribution relies on asymmetric lepton transverse-momentum thresholds, dilepton transverse-momentum cuts ($p_{\text{T}}^{e\mu} > 30\text{ GeV}$), and acoplanarity requirements that exploit the collinearity of $\tau$-lepton decay products.
\end{itemize}

\subsection{The Dynamic Nature of Survival Factors}

The eikonal soft survival probability, $S^2_{\text{eik}}$, cannot be treated as a constant overall normalization factor. Rather, it exhibits a pronounced dependence on the transverse impact-parameter profile of the colliding protons and the hard-scattering kinematics of the produced $W^+W^-$ pair.
\begin{itemize}
    \item \textit{Kinematic Suppression at High Mass:} Producing $W^+W^-$ pairs at high invariant masses ($M_{WW} \gtrsim 1\text{ TeV}$) requires the parent protons to emit energetic photons, which dynamically biases the interaction toward smaller transverse impact parameters ($b$). Closer spatial overlap increases the probability of secondary soft multi-parton interactions and color exchange, causing $S^2_{\text{eik}}(M_{WW})$ to decrease monotonically with increasing $M_{WW}$.
    \item \textit{Impact on BSM Extraction:} Because anomalous quartic gauge couplings manifest primarily as an excess of events in the high-$M_{WW}$ tail, neglecting or mismodeling the differential suppression of $S^2_{\text{eik}}(M_{WW})$ directly biases BSM interpretations. In particular, an unmodeled high-mass drop in the survival probability can partially mask a genuine EFT enhancement or distort extracted confidence intervals.
\end{itemize}

\subsection{EFT Validity and Unitarity Bounds}

Interpreting high-mass $\gamma\gamma \rightarrow W^+W^-$ distributions in terms of dimension-8 SMEFT operators introduces fundamental theoretical subtleties associated with partial-wave unitarity. Because dimension-8 operators scale as $f_i/\Lambda^4$, the corresponding BSM scattering amplitudes grow quadratically with the partonic center-of-mass energy ($\mathcal{M}_{\text{BSM}} \propto \hat{s}^2$), leading to an unphysical cubic growth of the cross-section ($\sigma_{\text{EFT}} \propto \hat{s}^3$) at multi-TeV energies.
\begin{itemize}
    \item \textit{Unitarity Violation Scale:} For current Run~2 sensitivity levels on tensor operators ($|f_{T,i}/\Lambda^4| \sim 0.5 \times 10^{-2}\text{ TeV}^{-4}$), tree-level partial-wave unitarity bounds are saturated at partonic center-of-mass energies around $\sqrt{\hat{s}} \sim 1.0\text{--}1.5\text{ TeV}$. Integrating the un-unitarized EFT cross-section above this threshold produces artificial tail inflation that overestimates experimental sensitivity.
    \item \textit{Clipping versus $K$-Matrix Unitarization:} Two primary mitigation strategies are adopted in collider analyses: abrupt kinematic truncation (\textit{clipping}), which sets the BSM amplitude to zero above a specified cutoff scale $M_{\gamma\gamma}^{\max} \le \Lambda$, and smooth dynamical unitarization schemes such as the $K$-matrix formalism~\cite{Alboteanu:2008my,Perez:2018zbi}. Because clipping introduces a sharp step-function dependence on $M_{\gamma\gamma}^{\max}$ while $K$-matrix unitarization modifies the differential shape across the transition region, reporting limits as a continuous function of the clipping scale alongside unitarized benchmarks is essential for transparent global SMEFT combinations.
\end{itemize}

\subsection{Roman Pot Acceptance and Alignment}

From an instrumental standpoint, realizing the full kinematic-closure potential of the AFP and CMS-TOTEM PPS forward proton spectrometers is constrained by the geometric and beam-optics acceptance of the Roman Pot stations.
\begin{itemize}
    \item \textit{Kinematic Acceptance Window:} Downstream tracking detectors positioned $\sim 200\text{--}220\text{ m}$ from the interaction point can only intercept scattered protons within a restricted range of fractional momentum loss ($0.02 \lesssim \xi \lesssim 0.20$). Protons with $\xi \lesssim 0.02$ remain inside the nominal LHC beam envelope, whereas those with $\xi \gtrsim 0.20$ are deflected into upstream beam-pipe collimators.
    \item \textit{Invariant Mass Coverage and Pile-up Combinatorics:} At $\sqrt{s} = 13\text{ TeV}$, this $\xi$ acceptance restricts double-tagged elastic measurements to an intermediate two-photon invariant mass window of $400\text{ GeV} \lesssim M_{\gamma\gamma} \lesssim 2.0\text{ TeV}$. Furthermore, at high instantaneous luminosities, accidental coincidences between a central inclusive $W^+W^-$ event and uncorrelated single-diffractive pile-up protons in the Roman Pots become a limiting background, underscoring the necessity of picosecond-level time-of-flight synchronization in Run~3 and the HL-LHC.
\end{itemize}

\section{Outlook}
\label{sec:outlook}

The future program for exploring $\gamma\gamma \rightarrow W^+W^-$ interactions spans three sequential experimental horizons, progressing from ongoing LHC Run~3 operations to the High-Luminosity LHC (HL-LHC) and next-generation circular lepton and energy-frontier colliders.

\subsection{LHC Run 3 and Pile-up Mitigation}

During LHC Run~3 ($\sqrt{s} = 13.6\text{ TeV}$), a primary experimental challenge lies in preserving exclusive signal efficiency under elevated pile-up densities ($\langle\mu\rangle \sim 50\text{--}60$). To mitigate random track overlap inside the primary vertex corridor, both general-purpose collaborations are deploying dedicated picosecond-resolution timing layers---specifically the High-Granularity Timing Detector (HGTD) in ATLAS~\cite{ATLAS:2020hgtd} and the MIP Timing Detector (MTD) in CMS~\cite{CMS:2019mtd}. Providing a four-dimensional ($4\text{D}$) vertex reconstruction with $\sim 30\text{--}50\text{ ps}$ time resolution allows central dilepton vertices to be synchronized in time with forward-tagged protons, maintaining high central track-veto efficiency without sacrificing signal acceptance.

\subsection{HL-LHC Upgrades and Forward Spectrometers}

The upcoming HL-LHC phase ($\sqrt{s} = 14\text{ TeV}$) is projected to accumulate an integrated luminosity of $3000\text{ fb}^{-1}$ to $4000\text{ fb}^{-1}$~\cite{Bandeira:2020NIM,Apollinari:2017CYR}, expanding the statistical sample by more than an order of magnitude and extending experimental sensitivity deep into the multi-TeV invariant mass tail ($M_{WW} > 2\text{ TeV}$):
\begin{itemize}
    \item \textit{Roman Pot Modernization:} Upgraded forward proton spectrometers within the AFP and PPS infrastructures will incorporate radiation-hard 3D silicon pixel sensors coupled with fast Cherenkov timing detectors~\cite{LHC-Forward-Physics:2014aba,ATLAS-TDR-PhaseII,CMS-TDR-PhaseII}. These upgrades enable continuous operation closer to the high-intensity beam core under extreme pile-up conditions ($\langle\mu\rangle \sim 200$).
    \item \textit{SMEFT Sensitivity Projections:} The combined statistical gain and improved pile-up rejection are projected to tighten the 95\% C.L. constraints on dimension-8 Wilson coefficients ($f_{M,i}/\Lambda^4$ and $f_{T,i}/\Lambda^4$) by roughly an order of magnitude relative to Run~2 bounds~\cite{Azzi:2019ocm,Cepeda:2019vrt}, probing effective new-physics scales well into the multi-TeV regime.
\end{itemize}

At the generator level (prior to detector reconstruction and trigger efficiencies), the combined fiducial cross-section for $\gamma\gamma \rightarrow W^+W^- \rightarrow e^\pm\mu^\mp\nu\bar{\nu}$ at the HL-LHC ($\sqrt{s} = 14\text{ TeV}$) reaches $\sigma_{\text{fid}} = 3.10 \pm 0.15\text{ fb}$, corresponding to expected signal event yields ($N = \sigma_{\text{fid}} \cdot \mathcal{L}_{\text{int}}$) of $9300 \pm 460$ events under the nominal ($3000\text{ fb}^{-1}$) and $12400 \pm 610$ events under the ultimate ($4000\text{ fb}^{-1}$) integrated luminosity benchmarks~\cite{Apollinari:2017CYR, Azzi:2019ocm, Harland-Lang:2020veo}.


\subsection{Future Circular Lepton Colliders: CEPC and FCC-ee}

Proposed high-luminosity circular electron-positron colliders offer an exceptionally pristine environment for precision studies of photon-induced vector-boson pair production ($e^+e^- \rightarrow e^+e^-W^+W^-$)~\cite{Manko:2020ww,Manko:2016lepton_ww}. Both the Circular Electron Positron Collider (CEPC)~\cite{CEPCStudyGroup:2018ghi} and the lepton stage of the Future Circular Collider (FCC-ee)~\cite{FCC:2018evy} are designed to operate across dedicated center-of-mass energy stages: the $Z$-pole ($\sqrt{s} \approx 91.2\text{ GeV}$, where $\gamma\gamma \rightarrow W^+W^-$ is kinematically forbidden below  $2M_W \approx 160.8\text{ GeV}$,
the $WW$ production threshold ($\sqrt{s} \approx 161\text{ GeV}$), the primary Higgs factory stage ($\sqrt{s} \approx 240\text{ GeV}$ for both CEPC and FCC-ee), and the $t\bar{t}$ threshold frontier ($\sqrt{s} \approx 360\text{--}365\text{ GeV}$).

\begin{figure}[htb!]
\centering
\includegraphics[width=0.58\textwidth]{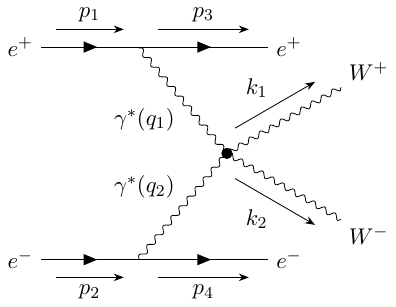}
\caption{Multi-channel scattering topology for photon-induced $W^+W^-$ pair production at next-generation circular lepton colliders ($e^+e^- \rightarrow e^+e^-W^+W^-$ via the Equivalent Photon Approximation), evaluated across CEPC~\cite{CEPCStudyGroup:2018ghi} and FCC-ee~\cite{FCC:2018evy} conceptual benchmarks.}
\label{fig:cepc_fccee_ww}
\end{figure}

Compared to hadron colliders, circular $e^+e^-$ facilities provide fundamental structural advantages:
\begin{itemize}
    \item \textit{Absence of QCD and Dissociative Backgrounds:} Because the initial-state beams consist of point-like leptons, proton dissociation uncertainties, soft eikonal survival penalties ($S^2_{\text{eik}}$), and hadronic pile-up tracks are entirely eliminated. 
Exact one-loop electroweak calculations of integrated and differential cross-sections~\cite{Manko:2020ww,Manko:2016lepton_ww} therefore serve directly as sub-percent theoretical standard candles.
    \item \textit{Near-Zero-Angle Forward Tagging:} As illustrated in Fig.~\ref{fig:cepc_fccee_ww}, bremsstrahlung photons radiated by ultra-relativistic $e^\pm$ beams are strongly peaked at small angles. Dedicated low-angle electromagnetic calorimeters and luminometers can tag scattered $e^+e^-$ pairs with high geometric acceptance, enabling full four-momentum reconstruction.
\item \textit{Access to Hadronic $W$-Decay Topologies:} Operating at $\sqrt{s} = 240\text{ GeV}$ and $350\text{--}365\text{ GeV}$ with multi-$\text{ab}^{-1}$ integrated luminosities yields large, background-free event samples~\cite{CEPCStudyGroup:2018ghi,FCC:2018evy}. 
The absence of QCD jet clutter enables full reconstruction of both semi-leptonic and fully hadronic ($W^+W^- \to q\bar{q}q\bar{q}$) final states~\cite{Brivio:2017btx}, providing direct access to $W$-boson polarization fractions and model-independent anomalous quartic coupling bounds.
\end{itemize}

The operational energy stages, target integrated luminosities, EPA photon-flux regimes, and projected cross-sections ($\sigma_{e^+e^- \rightarrow e^+e^-W^+W^-}$) across the CEPC~\cite{CEPCStudyGroup:2018ghi} and FCC-ee~\cite{FCC:2018evy} physics programs are summarized in Table~\ref{tab:cepc_fccee_stages}, while the corresponding expected event yields at the high-luminosity Higgs-factory and top-quark frontier stages are detailed in Table~\ref{tab:cepc_fccee_yields}~\cite{Manko:2020ww, Manko:2016lepton_ww}.

\begin{table}[htb!]
\caption{Projected operational stages, center-of-mass energies ($\sqrt{s}$), target integrated luminosities ($\mathcal{L}_{\text{int}}$), EPA photon-flux regimes, and $\gamma\gamma \rightarrow W^+W^-$ production cross-sections for 
CEPC~\cite{CEPCStudyGroup:2018ghi} and FCC-ee~\cite{FCC:2018evy}. }
\label{tab:cepc_fccee_stages}
\begin{adjustwidth}{-\extralength}{0cm}
\footnotesize
\newcolumntype{C}{>{\centering\arraybackslash}X}
\begin{tabularx}{\fulllength}{@{}l c C C C@{}}
\toprule
\textit{Collider / Operational Stage} & $\sqrt{s}$ [GeV] & $\mathcal{L}_{\text{int}}$ [$\text{ab}^{-1}$] & \textit{EPA Flux Status} & \textit{Projected $\sigma$ [pb]} \\
\midrule
\textbf{CEPC}~\cite{CEPCStudyGroup:2018ghi} & & & & \\
$Z$-Pole Factory & $91.2$ & $16.0\text{--}100.0$ & Kinematically blocked$^a$ & $0.00$ \\
$W^+W^-$ Threshold Stage & $161.0$ & $6.0$ & Near-threshold & $< 0.01$ \\
Higgs Factory Stage & $240.0$ & $5.6$ & Stable EPA & $0.15 \pm 0.01$ \\
$t\bar{t}$ Threshold Stage & $360.0$ & $0.5$ & Enhanced flux & $0.22 \pm 0.02$ \\
\midrule
\textbf{FCC-ee}~\cite{FCC:2018evy} & & & & \\
Tera-$Z$ Run Stage & $91.2$ & $150.0$ & Kinematically blocked$^a$ & $0.00$ \\
$W^+W^-$ Precision Stage & $157.0\text{--}163.0$ & $10.0$ & Near-threshold scan & $< 0.01$ \\
$Zh$ Higgs Factory Stage & $240.0$ & $5.0$ & Stable EPA & $0.15 \pm 0.01$ \\
Top-Quark Frontier Stage & $350.0\text{--}365.0$ & $1.5$ & Maximum circular flux & $0.28 \pm 0.03$ \\
\bottomrule
\multicolumn{5}{@{}l}{\footnotesize $^a$ Photon-induced pair production is strictly forbidden below the kinematic invariant mass threshold 
$\sqrt{s} < 2M_W \approx 160.8\text{ GeV}$.}
\end{tabularx}
\end{adjustwidth}
\end{table}

\begin{table}[htb!]
\caption{Summary of center-of-mass energies ($\sqrt{s}$), cross-sections ($\sigma_{e^+e^- \to e^+e^-W^+W^-}$), integrated luminosities ($\mathcal{L}_{\text{int}}$), and target signal event yields ($N$) for the exclusive $\gamma\gamma \rightarrow W^+W^-$ process at future $e^+e^-$ circular colliders~\cite{CEPCStudyGroup:2018ghi, FCC:2018evy, Manko:2020ww}.}
\label{tab:cepc_fccee_yields}
\begin{adjustwidth}{-\extralength}{0cm}
\footnotesize
\newcolumntype{C}{>{\centering\arraybackslash}X}
\begin{tabularx}{\fulllength}{@{}l c C c C@{}}
\toprule
\textit{Collider Benchmark} & $\sqrt{s}$ [GeV] & $\sigma$ [pb] & $\mathcal{L}_{\text{int}}$ [$\text{ab}^{-1}$] & \textit{Expected Event Yield ($N$)} \\
\midrule
CEPC (Higgs Factory)~\cite{CEPCStudyGroup:2018ghi} & $240$ & $0.15 \pm 0.01$ & $5.6$ & $(8.40 \pm 0.56) \times 10^5$ \\
FCC-ee (Higgs Factory)~\cite{FCC:2018evy} & $240$ & $0.15 \pm 0.01$ & $5.0$ & $(7.50 \pm 0.50) \times 10^5$ \\
FCC-ee (Top Frontier)~\cite{FCC:2018evy} & $350\text{--}365$ & $0.28 \pm 0.03$ & $1.5$ & $(4.20 \pm 0.45) \times 10^5$ \\
\bottomrule
\end{tabularx}
\end{adjustwidth}
\end{table}

\subsection{Energy-Frontier Horizons: FCC-hh and Muon Colliders}

On longer multi-decade timescales, future energy-frontier facilities will push two-photon vector-boson studies into the multi-TeV regime:
\begin{itemize}
    \item \textit{FCC-hh ($\sqrt{s} = 100\text{ TeV}$):} A $100\text{ TeV}$ hadron collider will enhance high-mass photon-induced $W^+W^-$ production rates by several orders of magnitude~\cite{Mangano:2016fvf}, enabling precision differential tests of electroweak symmetry breaking and vector-boson scattering at extreme partonic energies.
    \item \textit{High-Energy Muon Colliders ($\sqrt{s} = 3\text{--}30\text{ TeV}$):} Multi-TeV muon colliders combine the clean initial state of lepton machines with the multi-TeV kinematic reach of hadron accelerators~\cite{MuonCollider:2022xlm}. At multi-TeV energies, collinear electroweak boson and photon radiation from the muon beams grows logarithmically, effectively turning the collider into a high-luminosity vector-boson and photon-photon super-collider capable of probing dimension-8 operators directly without strong-interaction form-factor ambiguities~\cite{AlAli:2021gjj,Costantini:2020hcl}.
\end{itemize}

\section{Conclusions}
\label{sec:conclusion}

The study of $W$-boson pair production via photon-photon fusion ($\gamma\gamma \rightarrow W^+W^-$) at the LHC has matured from an exploratory electroweak benchmark into a high-precision pillar of modern collider physics. Full Run~2 measurements by the ATLAS and CMS collaborations at $\sqrt{s} = 13\text{ TeV}$ have established unambiguous observation of the process and validated both the Equivalent Photon Approximation~\cite{Budnev:1975po,vonWeizsacker:1934nji} and data-driven structure-function frameworks such as \textit{LUXqed}~\cite{Manohar:2016njn,Manohar:2017eqh} across multi-TeV scales. At the same time, dedicated leading- and next-to-leading-order analytical and numerical evaluations of both integrated and differential cross-sections---most notably invariant-mass ($d\sigma/dM_{WW}$), transverse-momentum,  and angular distributions~\cite{Manko:2020ww,Manko:2018ww_nlo,Manko:2016lepton_ww}---have clarified the role of virtual electroweak radiative damping and proton-dissociation dynamics in shaping high-energy kinematic tails.

By exploiting the color-singlet topology of ultra-peripheral photon exchange---characterized by central rapidity gaps and strict track-isolation vetoes ($n_{\text{tracks}} = 0$)~\cite{Khoze:2000wk,Bjorken:1992er}---experimental analyses suppress overwhelming QCD and $t\bar{t}$ backgrounds by up to five orders of magnitude~\cite{Ohnemus:1991kk}. Complementary forward proton tagging with the AFP~\cite{ATLAS:2021kxv} and CMS-TOTEM PPS~\cite{CMS:2020pni,CMS:2022gwa} Roman Pot spectrometers provides direct event-by-event measurement of the fractional proton momentum losses $\xi_{1,2}$, achieving full kinematic closure ($M_{\gamma\gamma} = \sqrt{s\xi_1\xi_2}$) despite undetected decay neutrinos~\cite{Pierzchala:2008xc}.

Together, central track-veto selections and forward proton tagging have yielded stringent, world-leading 95\% C.L. constraints on dimension-8 SMEFT operators parameterizing anomalous quartic $\gamma\gamma WW$ couplings~\cite{Aad:2020iws,CMS:2022gwa,Eboli:2006wa}. Continued progress toward the HL-LHC and future circular lepton colliders such as CEPC and FCC-ee will rely on tighter integration between exact one-loop electroweak differential calculations~\cite{Manko:2020ww,Denner:2000jv,Chiesa:2019nqb}, dynamical eikonal survival models~\cite{Khoze:2021gsc,Harland-Lang:2020veo}, and picosecond timing instrumentation, solidifying $\gamma\gamma \rightarrow W^+W^-$ as a premier precision probe of the electroweak sector.

\vspace*{6mm}
\vspace{3mm}
\noindent\textbf{Acknowledgments:} The authors express their gratitude to the ATLAS and CMS Collaborations for providing the public high-energy physics datasets and open-access statistical results that made this comprehensive review possible. The authors are also sincerely grateful to their colleagues from the Institute of Physics of the National Academy of Sciences of Belarus (Minsk, Belarus) and the Joint Institute for Nuclear Research (Dubna, Russia) for comprehensive discussions of the results, constructive criticism, and valuable recommendations. In addition, special thanks are extended to Prof.~Yu.\,A.~Kurochkin and Prof.~V.\,V.~Makarenko for insightful feedback, careful reading of the manuscript, and fruitful discussions.

\appendix
\section{Explicit Tensor Definitions of Dimension-8 aQGC Operators}
\label{appendix:tensors}

To define the explicit Lorentz transformations governing the anomalous gauge interactions inside the effective Lagrangian, the dimension-8 field-strength operators are constructed out of the SM Higgs doublet field ($\Phi$) and the non-Abelian electroweak gauge field-strength tensors. 

The $SU(2)_L$ and $U(1)_Y$ field-strength tensors, $W_{\mu\nu}^a$ ($a = 1, 2, 3$) and $B_{\mu\nu}$, are defined as follows:
\begin{equation}
\label{eq:w_tensor_def}
W_{\mu\nu}^a = \partial_\mu W_\nu^a - \partial_\nu W_\mu^a + g \epsilon^{abc} W_\mu^b W_\nu^c
\end{equation}
\begin{equation}
\label{eq:b_tensor_def}
B_{\mu\nu} = \partial_\mu B_\nu - \partial_\nu B_\mu
\end{equation}
where $g$ is the $SU(2)_L$ gauge coupling and $\epsilon^{abc}$ represents the totally antisymmetric structure constants of $SU(2)$.

\subsection{Mixed Operators ($\mathcal{O}_{M,i}$)}

The mixed operators present in the \'{E}boli basis combine the covariant derivatives of the Higgs doublet with the electroweak field-strength matrices. The three specific operators affecting the $\gamma\gamma \rightarrow W^+W^-$ scattering channel are defined as:
\begin{equation}
\label{eq:om0_def}
\mathcal{O}_{M,0} = \text{Tr}\left[ \widehat{W}_{\mu\nu} \widehat{W}^{\mu\nu} \right] \times \left[ (D_{\beta} \Phi)^{\dagger} D^{\beta} \Phi \right]
\end{equation}
\begin{equation}
\label{eq:om1_def}
\mathcal{O}_{M,1} = \text{Tr}\left[ \widehat{W}_{\mu\nu} \widehat{W}^{\nu\beta} \right] \times \left[ (D_{\beta} \Phi)^{\dagger} D^{\mu} \Phi \right]
\end{equation}
\begin{equation}
\label{eq:om7_def}
\mathcal{O}_{M,7} = (D_{\mu} \Phi)^{\dagger} \widehat{W}_{\beta\nu} \widehat{W}^{\beta\mu} D^{\nu} \Phi
\end{equation}
where 
$\widehat{W}_{\mu\nu} \equiv \sum_{a} W^{a}_{\mu\nu} \frac{\tau^{a}}{2}$ 
maps the field-strength variables directly into the generator algebra.

\subsection{Tensor Operators ($\mathcal{O}_{T,i}$)}

The tensor operators are independent of the scalar Higgs field and consist purely of contracted field-strength tensors. Due to their high concentration of derivative components, they scale strongly with energy and provide the tightest experimental signatures at high invariant masses ($M_{WW}$):
\begin{equation}
\label{eq:ot0_def}
\mathcal{O}_{T,0} = \text{Tr}\left[ \widehat{W}_{\mu\nu} \widehat{W}^{\mu\nu} \right] \times \text{Tr}\left[ \widehat{W}_{\alpha\beta} \widehat{W}^{\alpha\beta} \right]
\end{equation}
\begin{equation}
\label{eq:ot1_def}
\mathcal{O}_{T,1} = \text{Tr}\left[ \widehat{W}_{\alpha\mu} \widehat{W}^{\mu\beta} \right] \times \text{Tr}\left[ \widehat{W}_{\beta\nu} \widehat{W}^{\nu\alpha} \right]
\end{equation}
\begin{equation}
\label{eq:ot2_def}
\mathcal{O}_{T,2} = \text{Tr}\left[ \widehat{W}_{\alpha\mu} \widehat{W}^{\nu\beta} \right] \times \text{Tr}\left[ \widehat{W}_{\beta\nu} \widehat{W}^{\mu\alpha} \right]
\end{equation}

When interacting via the pure electromagnetic limit, the physical photon fields are projected from the $W_\mu^3$ and $B_\mu$ vectors via the standard Weinberg mixing relation:
\begin{equation}
\label{eq:photon_mixing}
A_\mu = B_\mu \cos\theta_W + W_\mu^3 \sin\theta_W
\end{equation}
By evaluating these specific insertions, the explicit vertices describing the anomalous $\gamma\gamma W^+W^-$ quartic kinematic coupling are derived directly for event generation inside matrix element calculators.

\bibliographystyle{unsrt}
\bibliography{references}

\end{document}